\documentclass[final,5p,twocolumn,numbers]{elsarticle}

\usepackage[english]{babel}
\usepackage{amsmath}
\usepackage{amssymb}
\usepackage{newtxtext}   
\usepackage{newtxmath}   
\usepackage{graphicx}
\usepackage{dcolumn}
\usepackage{bm}
\usepackage{enumitem}
\usepackage{booktabs}
\usepackage{hyperref}
\usepackage{xcolor}
\usepackage{etoolbox}

\hypersetup{
	colorlinks=true,
	linkcolor=blue,
	urlcolor=blue,
	citecolor=blue,
	pdftitle={Enforced engagement drives successive transitions toward public cooperation},
	pdfauthor={Shulan Li, Yuting Dong, Wenli Ding, Jun He, Attila Szolnoki}
}

\begin{document}
		\raggedbottom
		\setlength{\parskip}{0pt}
	\begin{frontmatter}

		\title{Enforced engagement drives successive transitions toward public cooperation}
		
		\author[inst1,inst2]{Shulan Li}
		\author[inst3]{Yuting Dong}
		\author[inst2,inst4]{Wenli Ding\corref{cor1}}	
		\author[inst5]{Jun He\corref{cor1}}
		\author[inst6]{Attila Szolnoki}
		\cortext[cor1]{~Corresponding authors.\\\hspace*{1.8em}\raggedright \textit{Email addresses:} \href{mailto:wenli_ding2026@outlook.com}{wenli\_ding2026@outlook.com} (Wenli Ding), \href{mailto:hejun@kmu.edu.cn}{hejun@kmu.edu.cn} (Jun He)}

		\affiliation[inst1]{
			organization={School of Accounting, Yunnan University of Finance and Economics},
			city={Kunming},
			postcode={650221},
			country={China}}
		
		\affiliation[inst2]{
			organization={Yunnan Key Laboratory of Cross-border Digital Economy (20254916CE340066)},
			city={Kunming},
			postcode={650214},
			country={China}}
		
		\affiliation[inst3]{
			organization={School of Statistics and Mathematics, Yunnan University of Finance and Economics},
			city={Kunming},
			postcode={650221},
			country={China}}
		
		\affiliation[inst4]{
			organization={School of Economics and Management, Kunming University},
			city={Kunming},
			postcode={650214},
			country={China}}

		\affiliation[inst5]{
			organization={School of Information Engineering, Kunming University},
			city={Kunming},
			postcode={650214},
			country={China}}

		\affiliation[inst6]{
			organization={Institute of Technical Physics and Materials Science, Centre for Energy Research},
			city={Budapest},
			postcode={1525},
			country={Hungary}}
		
		\begin{abstract}
		Prior agreements typically establish commitment but rely on separate enforcement arrangements, whereas deposit contracts combine both functions by refunding deposits upon compliance and forfeiting them upon defection; how this integration affects the evolutionary dynamics of cooperation remains unclear. We develop a public goods game with unconditional cooperators, defectors, and contract-first cooperators.
		The contract-first strategy incurs an additional cost to activate a group-wide deposit requirement before contributions are made. After the public-good interaction, compliant contributors recover their deposits, whereas defectors forfeit theirs; the forfeited deposits are redistributed among compliant contributors, thereby supporting compliance without external subsidies. As the deposit intensity increases, replicator-dynamics analysis reveals an analytically characterized transcritical bifurcation at which full defection loses local stability and a locally stable boundary coexistence between defectors and contract-first cooperators emerges. Along the baseline parameter path, a second transcritical bifurcation, identified through numerical continuation and center-manifold analysis, causes this boundary state to lose transverse stability and gives rise to a locally stable interior equilibrium where all three strategies coexist. Because forfeited deposits are redistributed within the group, the mechanism provides endogenous enforcement without external subsidies, while contract-first cooperators bear the institutional cost. It therefore offers an ex-ante route to supporting cooperation in online platforms, supply chains, and other organizations.
		\end{abstract}
		
		\begin{keyword}
			public goods game \sep deposit contract \sep replicator dynamics \sep transcritical bifurcation \sep redistribution
		\end{keyword}
	\end{frontmatter}

	\section{Introduction}
	\label{sec:introduction}
	
	Cooperation underlies collective action in ecological commons, supply chains, organizations, and digital platforms, yet it remains vulnerable to free-riding, since individuals can share in collective benefits without bearing a proportional share of their cost. This conflict between private incentives and collective welfare generates a pervasive tension famously termed the tragedy of the commons. This dynamic is classically modeled by the public goods game (PGG) in canonical form. When the private return on a contribution falls below its cost, defection is individually advantageous, even though universal defection leaves everyone worse off~\citep{axelrod1981evolution,Hardin1968}.
	
	Evolutionary theory has identified several mechanisms that promote cooperation, including kin selection~\citep{eberhard1975evolution}, direct reciprocity~\citep{van2012direct}, indirect reciprocity~\citep{nowak2005evolution}, network reciprocity~\citep{nowak1992evolutionary,gong2026cooperation,szolnoki2009topology,flores2024evolution}, and group selection~\citep{nowak2006five}. Beyond these mechanisms, institutional incentives can also sustain cooperation, with punishment receiving particular attention~\citep{brandt2003punishment,helbing_ploscb10,feng_s_c26,han2022institutional}. Experimental studies show that sanctioning free riders can maintain high contribution levels even when enforcement is costly to those who impose it~\citep{Fehr2000,fehr2002altruistic,henrich2006cooperation}. Evolutionary models further indicate that group structure, strong reciprocity, and reputation can facilitate the emergence of punishment~\citep{boyd2003evolution,bowles2004evolution,Sigmund2001,wang_q_c25}. Reward provides a complementary institutional incentive for cooperation~\citep{szolnoki2010reward,yan2024evolution,ohdaira_epjb21,xiao2023evolution,bianca2025evolution}. Conventional punishment, however, is imposed only after defection and requires punishers to bear the cost of enforcement. It may therefore reduce both individual and group payoffs and remain effective only within a limited range of cost parameters~\citep{dreber2008winners,nakamaru2005evolution,lee_hw_amc22}. It is also vulnerable to second-order free riders who benefit from enforcement without contributing to it~\citep{Heckathorn1989,Sigmund2007,szolnoki2017second}. Softened sanctions reduce the required penalties~\citep{Sasaki2012,sasaki2015commitment}, voluntary participation avoids unfavorable interactions~\citep{hauert2002volunteering,shi2020freedom}, social exclusion restricts defectors' access to collective benefits~\citep{sasaki2013evolution,li2015social,liu2019pool,liu_lj_rsif22}, and fine redistribution reallocates sanctioning revenues~\citep{Chen2014,Sasaki2015,shen2026cooperation}. However, these mechanisms either respond to observed behavior or avoid unfavorable interactions, while enforcement resources remain dependent on a separate process.

	A different line of research moves institutional intervention to the ex-ante stage. Prior-agreement models allow players to negotiate future behavior before interaction. In one-shot prisoner's dilemma games, the proposer bears an arrangement cost, while an accepting partner who subsequently defaults must pay compensation. When the arrangement cost is moderate and appropriately shared, such agreements can sustain higher levels of cooperation than ex-post punishment~\citep{han2013good}. Extensions of these models to public goods games introduce avoidance and restriction as responses to individuals who reject the agreement, with restriction becoming particularly effective in larger groups~\citep{han2015avoiding,song2026emergence}. A related approach asks players to support a punishment pool before the game, thereby coordinating subsequent sanctions through an institution. Such institutional commitment can promote cooperation, although its stability remains vulnerable to antisocial punishment and opportunistic behavior~\citep{garcia2019evolution}. Despite moving coordination ahead of the interaction, these mechanisms still separate commitment from enforcement. Prior agreements commit players to future contributions and rely on a separately specified compensation rule after default, whereas punishment-pool commitments finance an institution that implements sanctions later. Agreement formation also entails additional costs, and individuals may benefit from the resulting cooperation without participating in the commitment itself. Consequently, these models do not consider a performance-contingent asset that is posted before interaction, returned upon compliance, forfeited upon defection, and retained within the group to finance enforcement.
	
	To address this gap, we introduce a deposit contract into an $N$-person public goods game with unconditional cooperators, defectors, and contract-first cooperators. The mechanism is motivated by deposit arrangements widely used on e-commerce platforms, in supply chains, and in sharing systems, where participants place resources at stake before gaining access to an interaction. 
	In the proposed model, contract-first cooperators are willing to pay an additional contract cost to require every group member to post a deposit before participating in the traditional public goods game. Accordingly, whenever a contract-first cooperator is present in a group, the deposit requirement applies to all members. The public goods interaction then proceeds: cooperators contribute, and the resulting public-good return is shared among all participants. Upon completion, compliant contributors recover their deposits, whereas defectors forfeit them.

	The forfeited funds are then divided between two budget-balanced accounts, one shared among all compliant contributors and the other reserved for contract-first cooperators, who additionally bear the cost of establishing and maintaining the institution. Replicator-dynamic analysis shows that increasing the deposit intensity produces two successive transcritical bifurcations. Full defection first loses local stability and gives way to a stable $D$--$V$ boundary equilibrium. Once the deposit intensity exceeds a second threshold, this boundary state loses stability and a stable interior equilibrium emerges in which all three strategies coexist. Moreover, the deposit intensity governs the destabilization of full defection, the contract cost constrains institutional viability, and the redistribution share adjusts the composition of coexistence without shifting the local threshold at which contract-first cooperators invade full defection.
	By making the pledged asset simultaneously the commitment, the sanction, and the source of redistribution, the deposit contract converts forfeited resources into endogenous enforcement funds and creates an evolutionary path from full defection to stable institutional coexistence.

	The remainder of this paper is organized as follows. Section~\ref{sec:model} presents the model and analytical methods, Section~\ref{sec:results} reports the equilibrium and bifurcation results, and Section~\ref{sec:conclusion} discusses the main conclusions, theoretical implications and limitations.
	
	\section{Model and methods}
	\label{sec:model}
	
	\subsection{Model}
	\label{sec:model-setup}
	
	\paragraph{Population and strategies}
	We consider an $N$-person public goods game in an infinite population, where $N\geq3$.\footnote{We exclude $N=2$ because the boundary monotonicity and center-manifold coefficients used in the stability analysis become degenerate for two-player groups.} The population consists of unconditional cooperators ($C$), defectors ($D$), and contract-first cooperators ($V$), with frequencies $x$, $y$, and $z$, so the population state is restricted to the standard simplex, satisfying the non-negativity conditions $x, y, z \ge 0$ alongside the normalization $x+y+z=1$. In this setup, individuals adopting either the $C$ or $V$ strategy provide an investment of $c>0$ to the collective pool, while $D$-players withhold their contributions. In addition, $V$-players pay a contract cost $k\geq0$ per interaction, and their presence activates an ex-ante deposit contract.
	
	\paragraph{Public-good production}
	Individuals are randomly assigned to groups of size $N$. The total contribution in a group is multiplied by a synergy factor $r$, with $1<r<N$, and divided equally among all group members. The condition $r<N$ makes individual defection advantageous in the underlying one-shot public goods game, whereas $r>1$ ensures that each contribution increases the aggregate group payoff.
	
	\paragraph{Deposit contract}
	The deposit contract applies whenever a $V$-player is present in the group. Every group member then posts a deposit $d\geq0$ before contributions are made. After the public-good return is distributed among group members, compliant contributors recover their deposits, whereas defectors forfeit theirs. A refunded deposit carries no opportunity or discounting cost, and hence has no net payoff effect. The forfeited deposits are redistributed within the group through two accounts. A fraction $\beta\in[0,1]$ of the forfeited deposits is divided equally among the $V$-players, and the remaining fraction $1-\beta$ is divided equally among all the compliant contributors, so that each $V$-player receives transfers from both accounts.
	
	\paragraph{Institutional assumptions}

We make two institutional assumptions. First, membership is established before the public-goods interaction, so participants enter under a common set of rules and cannot refuse the deposit requirement or exit once the interaction begins. This setting can represent platform-mediated transactions in which a security deposit is required for access, or supply-chain agreements backed by a performance bond. A contract-first cooperator therefore activates an existing institutional rule rather than imposing a new contract on unwilling group members. Second, defectors are identified perfectly and forfeiture is fully enforced. The forfeited deposits are then redistributed within the group, making the redistribution mechanism internally budget-balanced. By contrast, the cost \(k\) paid by contract-first cooperators represents the resources required to administer the contract and is not returned through redistribution. These assumptions allow us to focus on enforcement after entry. If refusal or exit were permitted, participation would become part of the evolutionary process, and the activation rate, equilibrium structure, and stability thresholds could depend on outside options, participation costs, and how nonparticipants are treated.
	
	\paragraph{Group composition and payoffs}
	For a focal individual, let $i$, $j$, and $m$ denote the numbers of unconditional cooperators, defectors, and contract-first cooperators among its $N-1$ co-players, with $i+j+m=N-1$. For a focal $C$- or $D$-player, the indicator $\mathbb{I}_{m\geq1}$ equals one if $m\geq1$ and zero otherwise, recording whether the contract is active for a player who does not itself activate it; a focal $V$-player always activates the contract through its own presence. The resulting single-game payoffs are
	\begin{equation}
		\label{eq:payoffs}
		\left\{
		\begin{aligned}
			\pi_C
			&=
			\frac{rc(i+m+1)}{N}-c
			+d(1-\beta)\,\mathbb{I}_{m\geq1}
			\frac{j}{i+m+1},\\[4pt]
			\pi_D
			&=
			\frac{rc(i+m)}{N}
			-d\,\mathbb{I}_{m\geq1},\\[4pt]
			\pi_V
			&=
			\frac{rc(i+m+1)}{N}-c-k
			\\[-1pt]
			&\quad +d(1-\beta)\,\frac{j}{i+m+1}
			+\beta d\,\frac{j}{m+1}.
		\end{aligned}
		\right.
	\end{equation}
	In each expression, the first term is the focal player's share of the public good. When the contract is active, a focal $D$-player forfeits $d$, a focal $C$-player receives its share of the $(1-\beta)$ account, and a focal $V$-player additionally receives its share of the $\beta$ account reserved for contract-first cooperators. Thus, the contract penalizes defection through deposit forfeiture and compensates compliant contributors through the internal redistribution of forfeited funds.
	
	\subsection{Evolutionary dynamics}\label{sec:evolutionary-dynamics}
	\paragraph{Expected payoffs.}
	Consider a focal individual who plays the game with \(n=N-1\)
	co-players. Under random matching, let \(i\), \(j\), and
	\(m=n-i-j\) denote the numbers of unconditional cooperators,
	defectors, and contract-first cooperators among these co-players,
	respectively. The probability of observing the group composition
	\((i,j,m)\) is
	\[
	\Pr(i,j,m)
	=
	\frac{n!}{i!\,j!\,m!}\,
	x^i y^j z^m,
	\qquad
	i+j+m=n.
	\]
	The expected payoff associated with strategy
	\(l\in\{C,D,V\}\) is consequently
	\[
	P_l
	=
	\sum_{i=0}^{n}
	\sum_{j=0}^{n-i}
	\binom{n}{i}
	\binom{n-i}{j}
	x^i y^j z^{n-i-j}
	\pi_l(i,j,n-i-j).
	\]
	
	To simplify the evaluation of these expectations, we introduce four
	auxiliary quantities. First, define the contract-activation probability
	by
	\[
	H(z)
	:=
	\Pr(m\geq1),
	\qquad
	m\sim\operatorname{Bin}(n,z).
	\]
	Thus, \(H(z)\) is the probability that the co-player group contains
	at least one contract-first cooperator. Next, define
	\[
	\Phi(y)
	:=
	\begin{cases}
		\dfrac{y-y^{n+1}}{1-y},
		& 0\leq y<1,\\[8pt]
		n,
		& y=1.
	\end{cases}
	\]
	The remaining two redistribution quantities are
	\[
	\Gamma(y,z)
	=
	y\sum_{q=0}^{n-1}(1-z)^q
	\]
	and
	\[
	\Omega(x,y,z)
	=
	\Phi(y)
	-
	y\sum_{q=0}^{n-1}
	(x+y)^{n-1-q}y^q.
	\]
	
	These quantities correspond to different components of the contract
	mechanism. The activation probability \(H(z)\) applies to a focal
	non-\(V\) player. For a focal \(V\)-player, \(\Phi(y)\) and
	\(\Gamma(y,z)\) give the expected redistribution ratios from the
	compliant-contributor account and the contract-holder account,
	respectively. For a focal \(C\)-player, \(\Omega(x,y,z)\) gives the
	expected ratio received from the compliant-contributor account when
	contract-first cooperation is present among the co-players. All four
	quantities are finite on the closed population simplex. Their
	combinatorial derivations are presented in~\ref{app:redistribution-identities}.
	
	A randomly sampled co-player contributes with probability \(x+z\).
	Therefore, the expected number of contributing co-players is
	\[
	\mathbb{E}[i+m]
	=
	n(x+z).
	\]
	Combining the expected public-good return with the contribution cost,
	contract cost, deposit forfeiture, and redistribution transfers gives
	\[
	\begin{aligned}
		P_C
		&=
		\frac{rc\bigl[1+n(x+z)\bigr]}{N}
		-c
		+d(1-\beta)\,\Omega(x,y,z),\\
		P_D
		&=
		\frac{rcn(x+z)}{N}
		-dH(z),\\
		P_V
		&=
		\frac{rc\bigl[1+n(x+z)\bigr]}{N}
		-c-k
		+d(1-\beta)\,\Phi(y)
		+\beta d\,\Gamma(y,z).
	\end{aligned}
	\]
	The fractions containing \(rc\) represent the expected public-good
	returns. The remaining terms capture contribution and contract costs,
	forfeited deposits, and transfers from the two redistribution
	accounts.
	\paragraph{Relative payoffs and parameter simplification}
	Since the evolutionary trajectories of replicator equations are driven by relative fitness rather than absolute payoffs, we can replace $y$ with $1 - x - z$. To simplify the subsequent mathematical analysis, we introduce a net baseline parameter, denoted by
	\begin{equation}
		\label{eq:a}
		a = c \left( \frac{r}{N} - 1 \right),
	\end{equation}
	and write
	\[
	\begin{aligned}
		A(x,z)
		&=P_C-P_D\\
		&=
		a+dH(z)
		+d(1-\beta)\,\Omega(x,y,z),\\
		B(x,z)
		&=P_V-P_D\\
		&=
		a-k+dH(z)
		+d(1-\beta)\,\Phi(y)
		+\beta d\,\Gamma(y,z).
	\end{aligned}
	\]
	Because $1<r<N$, one has $a<0$, representing the marginal payoff disadvantage of contributing in the underlying public-goods game. In $A$, this disadvantage is offset by avoiding deposit forfeiture and by the focal $C$-player's expected share of the compliant account. In $B$, the contract-first cooperator additionally pays $k$ and receives transfers from both redistribution accounts. After imposing the simplex constraint, $A$ and $B$ depend only on the reduced coordinates $(x,z)$.
	
	\paragraph{Replicator dynamics}
	Under payoff-proportional selection, the strategy frequencies evolve according to the deterministic replicator equations~\citep{TaylorJonker1978,Hofbauer1998}. The mean population payoff is
	\[
	\bar P=xP_C+yP_D+zP_V,
	\]
	and the evolutionary dynamics are
	\[
	\left\{
	\begin{aligned}
		\dot{x}&=x(P_C-\bar P),\\
		\dot{y}&=y(P_D-\bar P),\\
		\dot{z}&=z(P_V-\bar P).
	\end{aligned}
	\right.
	\]
	A strategy grows in frequency exactly when its expected payoff exceeds the population mean. Using the simplex constraint $y=1-x-z$ and the payoff differences defined above, the mean payoff takes the equivalent form
	\[
	\bar P=P_D+xA(x,z)+zB(x,z).
	\]
	Suppressing the common arguments \((x,z)\) of \(A\) and \(B\), substitution into the replicator equations yields the reduced planar system
	\begin{equation}
		\label{eq:planar}
		\left\{
		\begin{aligned}
			\dot{x}
			&=
			x\bigl[A-xA-zB\bigr],\\
			\dot{z}
			&=
			z\bigl[B-xA-zB\bigr].
		\end{aligned}
		\right.
	\end{equation}
	This reduction is exact on \(S_3\) and preserves the equilibria together with their local stability. Because each replicator equation contains the corresponding strategy frequency as a multiplicative factor, the simplex and each of its boundary edges are invariant under the evolutionary flow. System~\eqref{eq:planar}, together with the payoff differences \(A\) and \(B\), fully specifies the dynamics analyzed below. The derivatives of the payoff differences and the general Jacobian matrix used in the stability analysis are provided in~\ref{app:stability}. We use Jacobian linearization, center-manifold reduction, and numerical continuation to characterize the vertex, boundary, and interior equilibria and the bifurcations connecting them.
	
	\section{Results}
	\label{sec:results}
	We begin by deriving the equilibrium structure analytically and subsequently evaluate its realization along selected parameter paths. The numerical calculations below use, except where noted,
	\[
	N=5,\qquad r=3,\qquad c=1,
	\]
	which implies
	\[
	n=N-1=4,
	\qquad
	a=\frac{rc}{N}-c=-0.4.
	\]
	All numerical calculations are performed on the state simplex \(S_3\). The analytical conditions derived below remain valid throughout the admissible parameter ranges specified in the model. We set \(c=1\) to normalize the payoff scale and choose \(N=5\) and \(r=3\) as a representative small-group setting satisfying \(1<r<N\). The baseline values \(k=0.25\) and \(\beta=0.45\) are illustrative and are chosen so that the main equilibrium regimes can be clearly observed as \(d\) varies. They are not intended as empirical estimates. Figure 7 explores the local-stability regions over broader parameter ranges beyond this baseline configuration.
	
	\subsection{Analytical equilibrium structure}
	
	\paragraph{Vertex equilibria and the first stability transition}
	
	The three homogeneous populations correspond to the following simplex vertices:
	\[
	C:\ x=1,y=0,z=0,
	\]
	\[
	D:\  x=0,y=1,z=0,
	\]
	\[
	V:\  x=0,y=0,z=1,
	\]
	These vertices represent homogeneous populations of unconditional cooperators, defectors, and contract-first cooperators, respectively; the simplex constraint sets the two unlisted coordinates to zero in each case.
	
	At the full-cooperation vertex \(C\), a rare defector has the payoff advantage
	\[
	P_D-P_C
	=
	c-\frac{rc}{N}
	>0,
	\]
	where the inequality follows from \(r<N\). Hence, the pure-$C$ equilibrium is locally unstable to defector invasion.
	
	At the pure contract-first cooperator vertex \(V\), an ordinary cooperator makes the same contribution as a contract-first cooperator but avoids the contract cost. Consequently,
	\[
	P_C-P_V=k.
	\]
	Therefore, \(V\) is locally unstable to invasion by unconditional cooperators when \(k>0\), whereas it is nonhyperbolic in the \(C\) direction when \(k=0\).
	
	The full-defection vertex \(D\) provides the relevant benchmark for assessing whether cooperation can emerge in a defector-dominated population. Evaluating the Jacobian of system~\eqref{eq:planar} at \(D\) gives
	\begin{equation}
		J_D=
		\operatorname{diag}\!\left(a,\,a-k+dn\right),
		\label{eq:JD}
	\end{equation}
	as detailed in~\ref{app:defection-stability}. The two eigenvalues are therefore
	\[
	\lambda_C=a
	\qquad\text{and}\qquad
	\lambda_V=a-k+dn.
	\]
	The first represents the invasion fitness of a rare ordinary cooperator, whereas the second represents the invasion fitness of a rare contract-first cooperator.
	
	Using the definition of \(a\) in Eq.~\ref{eq:a}, the restriction \(1<r<N\) gives \(a<0\). Hence, unconditional cooperators cannot invade the full-defection equilibrium. In contrast, the eigenvalue \(\lambda_V=a-k+dn\) varies with the deposit intensity. Setting \(\lambda_V=0\) yields the critical deposit level
	\begin{equation}
		d_c=\frac{c+k-\frac{rc}{N}}{N-1}.
		\label{eq:dc}
	\end{equation}
	This threshold balances the net cost \(c-rc/N+k\) borne by a rare contract-first cooperator against the forfeited deposits \(dn\) contributed by its \(n\) defecting co-players. When \(d<d_c\), both eigenvalues are negative, so \(D\) is hyperbolic and locally asymptotically stable. When \(d>d_c\), \(\lambda_V>0\), and \(D\) becomes locally unstable to invasion by contract-first cooperators. These conclusions concern the local dynamics near \(D\) and do not imply either global convergence or global instability on the strategy simplex.
	
	At \(d=d_c\), the \(V\)-invasion eigenvalue vanishes, rendering linearization inconclusive along the \(D\)--\(V\) direction. A center-manifold reduction yields
	\begin{equation}
		\dot u
		=
		-d_c\binom{n}{2}u^2
		+
		O(u^3),
		\label{eq:center-manifold-D}
	\end{equation}
	where \(u\) denotes a local coordinate along the \(D\)--\(V\) edge. Introducing the unfolding parameter \(\mu=d-d_c\) gives
	\[
	\dot u
	=
	n\mu u
	-
	d_c\binom{n}{2}u^2
	+
	O(\mu u^2+u^3).
	\]
	For \(N\geq 3\), the quadratic coefficient is nonzero under the maintained parameter restrictions. The nontrivial equilibrium branch therefore satisfies
	\[
	u_*(\mu)
	=
	\frac{2\mu}{d_c(n-1)}
	+
	O(\mu^2),
	\]
	and lies in the admissible region for \(\mu>0\). Thus, at \(d=d_c\), the full-defection equilibrium and the nontrivial \(D\)--\(V\) branch exchange tangential stability, establishing a transcritical boundary bifurcation. The center-manifold expansion is derived in ~\ref{app:defection-stability}.
	\paragraph{Boundary equilibria and transverse invasion}
	
	Having classified the vertices, we next examine the three invariant edges of the strategy simplex. Along the \(C\)--\(D\) edge, the contract is inactive, and
	\[
	A(x,0)=a<0.
	\]
	Hence, the flow is directed from \(C\) toward \(D\), and no nontrivial \(C\)--\(D\) equilibrium exists. Along the defect-free \(C\)--\(V\) edge, no deposits are forfeited and
	\[
	P_C-P_V=k.
	\]
	Thus, when \(k>0\), the flow is directed from \(V\) toward \(C\), whereas when \(k=0\), the entire edge consists of nonhyperbolic equilibria. Consequently, for \(k>0\), only the \(D\)--\(V\) edge can support a nontrivial boundary coexistence equilibrium. The corresponding edge dynamics are derived in ~\ref{app:remaining-boundary-existence}.
	
	Use the contract-first-cooperator frequency \(z\) as the coordinate
	along the invariant \(D\)--\(V\) boundary. The unconditional-cooperator
	frequency vanishes on this boundary, and population normalization
	determines the remaining defector frequency. The activation
	probability \(H(z)\) has already been defined in the preceding
	subsection.
	
	For the boundary analysis, introduce the polynomial
	\begin{equation}
		h(z)
		:=
		\sum_{q=0}^{n-1}(1-z)^q,
		\qquad
		0\leq z\leq1.
		\label{eq:h-def}
	\end{equation}
	The product of \(z\) and this polynomial coincides with the activation
	probability \(H(z)\). Unlike the corresponding quotient expression,
	the polynomial definition remains valid at \(z=0\). Its endpoint
	values are
	\[
	h(0)=n,
	\qquad
	h(1)=1.
	\]
	For \(N\geq3\), \(h\) is continuous and strictly decreasing over
	\([0,1]\).
	
	Define the net cost threshold as
	\[
	T:=c+k-\frac{rc}{N}.
	\]
	Substitution of the redistribution identities into the boundary payoff
	difference gives
	\[
	B(0,z)=dh(z)-T.
	\]
	Consequently, for \(0<z<1\), the selection gradient along the boundary
	can be expressed as
	\[
	\frac{\dot z}{z(1-z)}
	=
	dh(z)-T.
	\]
	
	Let \(z^*\in(0,1)\) denote a nonvertex rest point on this boundary,
	and denote the resulting equilibrium by \(E_{DV}\). Equality between
	the defector and contract-first-cooperator payoffs is equivalent to
	\[
	h(z^*)=\frac{T}{d}.
	\]
	Because \(h\) decreases continuously from \(n\) to \(1\), this equation
	has exactly one solution in the open interval if and only if
	\[
	1<\frac{T}{d}<n.
	\]
	For \(d>0\), the same requirement becomes
	\begin{equation}
		d<T<dn.
		\label{eq:dv-existence}
	\end{equation}
	The upper equality \(T=dn\) places the solution at the full-defection
	vertex, whereas the lower equality \(T=d\) places it at the pure-\(V\)
	vertex.
	
	Introducing
	\[
	d_c:=\frac{T}{n},
	\]
	the existence interval can alternatively be written as
	\[
	d_c<d<T.
	\]

	Thus, the nonvertex \(D\)--\(V\) equilibrium emerges from the
	full-defection vertex at \(d=d_c\) and reaches the pure-\(V\) vertex
	at \(d=T\).
	
At this endpoint, the nontrivial \(D\)--\(V\) branch meets the pure-\(V\) equilibrium at \(d=T\) and exchanges tangential stability with it. This boundary transcritical bifurcation is distinct from the boundary–interior transition that governs the main sequence of attracting states along the baseline parameter path. By this point, the interior branch is already locally asymptotically stable, whereas the pure-\(V\) equilibrium remains vulnerable to invasion by unconditional cooperators when \(k>0\).
	
	A complete proof of the existence and uniqueness of the
	\(D\)--\(V\) branch, including its two boundary endpoints, is provided
	in~\ref{app:dv-existence}.

	The eigenvalue associated with perturbations tangent to the
	\(D\)--\(V\) boundary is
	\[
	\lambda_z
	=
	z^*(1-z^*)d h'(z^*).
	\]
	Since \(0<z^*<1\), \(d>0\), and \(h'(z^*)<0\), this eigenvalue is
	strictly negative. Hence, \(E_{DV}\) attracts nearby states restricted
	to the boundary.
	
	Stability in the full simplex additionally depends on perturbations in
	the unconditional-cooperator direction. At the boundary rest point,
	the condition \(dh(z^*)=T\) eliminates the quotient involving the
	activation probability and gives the following compact expression for
	the transverse eigenvalue:
	\begin{equation}
		\lambda_x
		=
		a+z^*T
		+
		(1-\beta)
		\left[
		(1-z^*)T
		-dn(1-z^*)^n
		\right].
		\label{eq:lambda-x}
	\end{equation}
	The term \(a+z^*T\) captures the baseline payoff effect and deposit
	recovery, while the term multiplied by \(1-\beta\) represents the net
	transfer from the compliant-contributor account.
	
	The boundary equilibrium is locally asymptotically stable in the full
	simplex when \(\lambda_x<0\). If \(\lambda_x>0\), a rare unconditional
	cooperator has positive invasion fitness and nearby interior states
	move away from the boundary equilibrium. At \(\lambda_x=0\), the
	equilibrium is nonhyperbolic, so nonlinear terms determine whether an
	interior equilibrium branch meets the \(D\)--\(V\) branch.
	
	The tangential and transverse eigenvalues are derived in~\ref{app:dv-stability}. The corresponding
	boundary--interior bifurcation is analyzed in~\ref{app:boundary-interior-bifurcation}.

	\paragraph{Interior coexistence}
	
	Once the \(D\)--\(V\) boundary equilibrium becomes vulnerable to invasion by unconditional cooperators, the system may support coexistence among all three strategies. At an interior equilibrium \(E_*\), the state coordinates satisfy \(x=x^*>0\), \(y=y^*>0\), and \(z=z^*>0\). All three strategies must then obtain the same expected payoff. Using the payoff differences, this requirement becomes
	\begin{equation}
		\begin{aligned}
			A(x^*,z^*)&=0,\\
			B(x^*,z^*)&=0.
		\end{aligned}
		\label{eq:internal-equilibrium}
	\end{equation}
	These two equations characterize an interior equilibrium because the coefficient matrix linking the reduced vector field to \((A,B)\) has determinant \(y^*>0\) inside the simplex. The detailed derivation is provided in~\ref{app:interior-existence}.
	
	Let \(J_*\) denote the Jacobian matrix of the reduced system evaluated at \(E_*\). The interior equilibrium is locally asymptotically stable if
	\begin{equation}
		\operatorname{tr}(J_*)<0,
		\qquad
		\det(J_*)>0.
		\label{eq:internal-stability}
	\end{equation}
	If \(\det(J_*)<0\), the equilibrium is a saddle. If \(\det(J_*)>0\) and \(\operatorname{tr}(J_*)>0\), it is unstable. Linearization is inconclusive when \(\det(J_*)=0\), or when \(\operatorname{tr}(J_*)=0\) with \(\det(J_*)>0\). The explicit Jacobian together with its trace and determinant is given in~\ref{app:interior-stability}.
	
	The analytical results therefore establish a local, parameter-dependent sequence of stability transitions. For \(d<d_c\), the full-defection equilibrium \(D\) is locally asymptotically stable. When \(d_c<d<T\), a unique \(D\)--\(V\) boundary equilibrium exists and is stable along the boundary. It is locally asymptotically stable in the full simplex when \(\lambda_x<0\), but becomes transversely unstable when \(\lambda_x\) changes sign. If an interior equilibrium branch intersects the boundary branch and satisfies the conditions in Eq.~\eqref{eq:internal-stability}, this loss of transverse stability can be accompanied by the emergence of locally stable three-strategy coexistence. The numerical phase portraits and continuation diagrams below show how this sequence is realized along the selected parameter paths.
	
	Table~\ref{tab:equilibrium-summary} summarizes the equilibrium classes and the local stability conditions used in the numerical analysis.
	
	\begin{table*}[t]
		\centering
		\small
		\setlength{\tabcolsep}{4pt}
		\renewcommand{\arraystretch}{1.18}
		\caption{Existence conditions and local stability classification of the equilibrium classes on the strategy simplex. Here, \(d_c=(c+k-rc/N)/(N-1)\) and \(T=c+k-rc/N\).}
		\label{tab:equilibrium-summary}
		\begin{tabular}{p{0.19\textwidth}p{0.27\textwidth}p{0.48\textwidth}}
			\toprule
			Equilibrium class
			& Existence condition
			& Local classification within the simplex \\
			\midrule
			
			Pure \(C\)
			& \(x=1\); all admissible parameters
			& Unstable to invasion by \(D\), since \(P_D-P_C=-a>0\). \\
			\addlinespace[3pt]
			
			Pure \(D\)
			& \(y=1\); all admissible parameters
			& Locally asymptotically stable for \(d<d_c\); nonhyperbolic at \(d=d_c\); unstable to invasion by \(V\) for \(d>d_c\). \\
			\addlinespace[3pt]
			
			Pure \(V\)
			& \(z=1\); all admissible parameters
			& Unstable to invasion by \(C\) when \(k>0\); nonhyperbolic in the \(C\) direction when \(k=0\). \\
			\addlinespace[3pt]
			
			\(C\)--\(D\) edge
			& No nontrivial equilibrium
			& No interior edge equilibrium exists because the flow is directed from \(C\) to \(D\) when \(a<0\). \\
			\addlinespace[3pt]
			
			\(C\)--\(V\) continuum
			& \(k=0\)
			& Neutral along the \(C\)--\(V\) edge and therefore nonhyperbolic; transverse stability depends on the remaining parameters. \\
			\addlinespace[3pt]
			
			\(D\)--\(V\) boundary equilibrium \(E_{DV}\)
			& \(x=0\), \(0<z^*<1\), \(d_c<d<T\)
			& Stable along the \(D\)--\(V\) edge; locally asymptotically stable in the simplex when \(\lambda_x<0\), transversely unstable when \(\lambda_x>0\), and nonhyperbolic when \(\lambda_x=0\). \\
			\addlinespace[3pt]
			
			Interior equilibrium \(E_*\)
			& \(A(x^*,z^*)=B(x^*,z^*)=0\), with \(x^*,y^*,z^*>0\)
			& Locally asymptotically stable when \(\operatorname{tr}(J_*)<0\) and \(\det(J_*)>0\); unstable when \(\operatorname{tr}(J_*)>0\) and \(\det(J_*)>0\); a saddle when \(\det(J_*)<0\). Linearization is inconclusive when \(\det(J_*)=0\), or when \(\operatorname{tr}(J_*)=0\) and \(\det(J_*)>0\). \\
			
			\bottomrule
		\end{tabular}
	\end{table*}

	\subsection{Effect of the deposit intensity}
	
	\begin{figure*}[htbp]
		\centering
		\includegraphics[width=\textwidth]{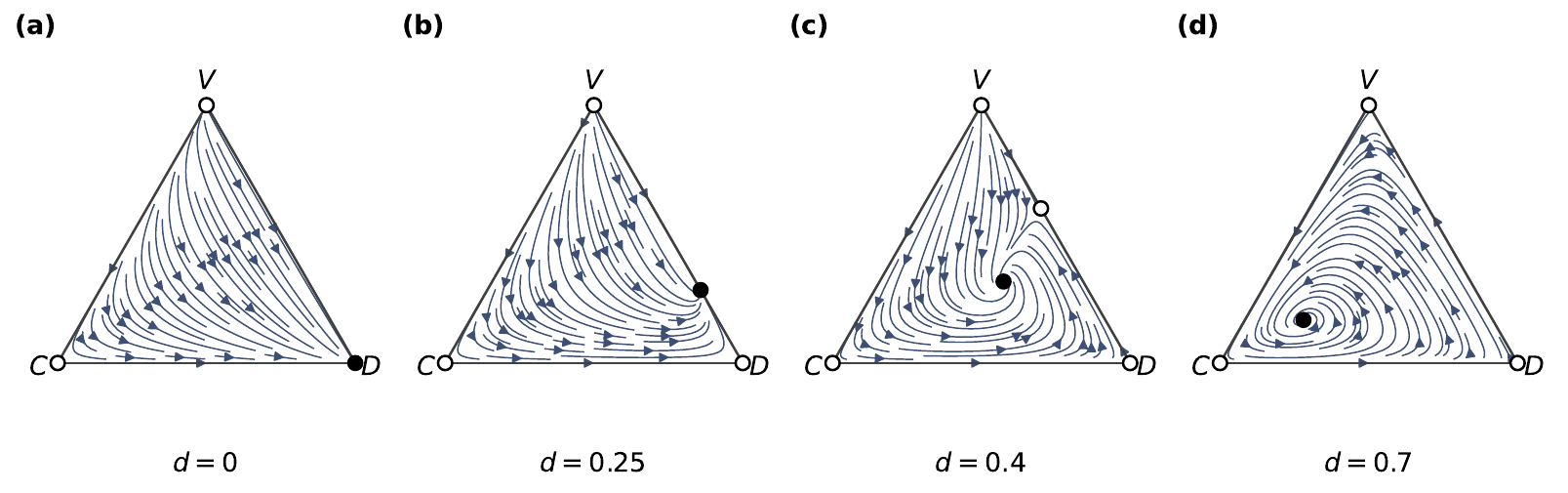}
		\caption{\textbf{Increasing the deposit intensity drives a transition from full defection to \(D\)--\(V\) boundary coexistence and then to interior three-strategy coexistence.} Phase portraits of the reduced replicator dynamics on the simplex \(S_3\) for \(d=0\), \(0.25\), \(0.40\), and \(0.70\), with \(k=0.25\) and \(\beta=0.45\). The case \(d=0\) represents the no-deposit benchmark. The vertices correspond to homogeneous populations of unconditional cooperators (\(C\)), defectors (\(D\)), and contract-first cooperators (\(V\)), while the streamlines indicate the direction of the replicator flow. Solid circles denote locally asymptotically stable equilibria, hollow circles denote saddle or unstable equilibria, and triangles denote nonhyperbolic equilibria.}
		\label{fig:d_gradient}
	\end{figure*}
	
	We first isolate the role of the deposit intensity in destabilizing full defection and reshaping the attracting state. Holding the contract cost at \(k=0.25\) and the redistribution coefficient at \(\beta=0.45\), we vary \(d\) across the analytical thresholds derived above. The resulting changes in the phase portraits are shown in Fig.~\ref{fig:d_gradient}.
	
	According to Eq.~\eqref{eq:dc}, the full-defection equilibrium \(D\) loses local stability when
	\[
	d>d_c=\frac{c+k-\frac{rc}{N}}{N-1}.
	\]
	Under the present parameter values,
	\[
	T=c+k-\frac{rc}{N}=0.65,
	\qquad
	d_c=\frac{T}{n}=0.1625.
	\]
	Thus, \(D\) is locally asymptotically stable for \(d<d_c\), nonhyperbolic at \(d=d_c\), and locally unstable to invasion by \(V\) for \(d>d_c\).
	
	When \(d=0\), all forfeiture and redistribution terms vanish. The contract-first cooperator strategy is then strictly dominated by ordinary cooperation, since
	\[
	\pi_V=\pi_C-k<\pi_C.
	\]
	The eigenvalues at \(D\) are \(a=-0.4\) and \(a-k=-0.65\), and the streamlines converge to the locally asymptotically stable full-defection equilibrium.
	
	When \(d=0.25\),
	\[
	d_c=0.1625<d=0.25<T=0.65<dn=1.
	\]
	Thus, \(d>d_c\), and the boundary-existence condition \(d<T<dn\) is satisfied. Equation~\eqref{eq:dv-existence} therefore guarantees a unique nontrivial \(D\)--\(V\) boundary equilibrium,
	\[
	x^*=0,\qquad y^*\approx0.7171,\qquad z^*\approx0.2829.
	\]
	Its transverse eigenvalue is
	\[
	\lambda_x\approx-0.1052.
	\]
	
	Because the tangential eigenvalue is also negative, this boundary equilibrium is locally asymptotically stable in the full simplex, consistent with the displayed streamlines. Thus, at this deposit intensity, contract-first cooperators can invade full defection, but unconditional cooperators cannot invade the resulting \(D\)--\(V\) coexistence state.
	
	When \(d=0.4\),
	\[
	d_c=0.1625<d=0.4<T=0.65<dn=1.6,
	\]
	so the boundary-existence condition remains satisfied.
	The corresponding boundary equilibrium is
	\[
	x^*=0,\qquad y^*\approx0.4004,\qquad z^*\approx0.5996,
	\]
	but its transverse eigenvalue is positive,
	\[
	\lambda_x\approx 0.1102.
	\]
	It is therefore attracting along the \(D\)--\(V\) edge but unstable to invasion by unconditional cooperators in the full simplex. The interior streamlines instead converge to a locally asymptotically stable three-strategy equilibrium. When \(d=0.70\), the condition \(d<T\) is violated, and the nontrivial \(D\)--\(V\) boundary equilibrium no longer exists. The attracting equilibrium remains in the interior, beyond the upper endpoint of the boundary branch.
	
	The interior equilibria obtained for \(d=0.40\) and \(d=0.70\), together with the eigenvalues of their Jacobian matrices, are
	\setlength{\arraycolsep}{3pt} 
	\[
	\begin{array}{c|ccc|c}
		d & \text{share of }C & \text{share of }D & \text{share of }V & \text{eigenvalues of } J_*\\
		\hline
		0.40 & 0.2676 & 0.4165 & 0.3159 & -0.0885 \pm 0.1245\,\mathrm{i}\\
		0.70 & 0.6360 & 0.1971 & 0.1670 & -0.0431 \pm 0.2269\,\mathrm{i}
	\end{array}
	\]
	Both equilibria satisfy the trace--determinant conditions in Eq.~\eqref{eq:internal-stability}. Their eigenvalues have negative real parts and nonzero imaginary parts, indicating that both equilibria are locally asymptotically stable foci. Accordingly, nearby trajectories converge to them through damped oscillations.
	
	Along this parameter continuation, the attracting state changes successively from full defection to \(D\)--\(V\) boundary coexistence and finally to interior three-strategy coexistence. Three analytical conditions organize this sequence. The threshold \(d_c\) determines the local stability of full defection, the inequality \(d<T<dn\) determines the existence of the nontrivial boundary equilibrium, and the sign of \(\lambda_x\) determines its transverse stability. These analytical and numerical results characterize the selected parameter path and do not constitute a global convergence result for the entire simplex. We next examine whether the coexistence regimes remain viable as the cost of maintaining the contract increases.
	
	\subsection{Effect of the contract cost}
	
	\begin{figure*}[htbp]
		\centering
		\includegraphics[width=\textwidth]{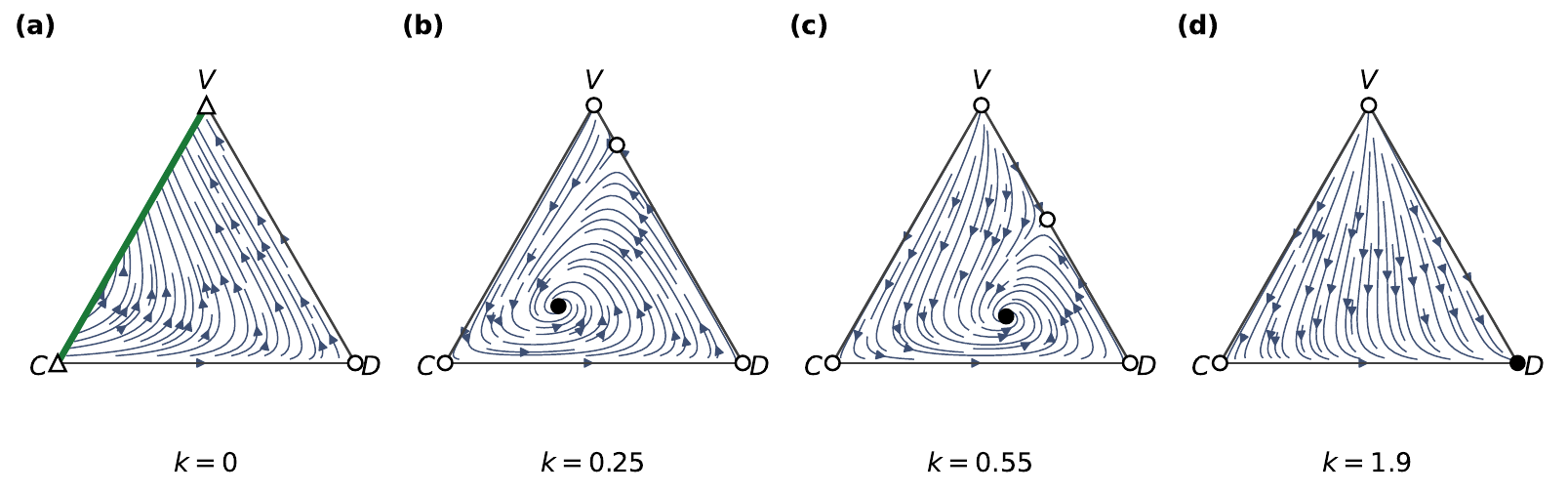}
		\caption{\textbf{A sufficiently large contract cost eliminates the invasion advantage of contract-first cooperators and restores full defection as the attracting state.} Phase portraits of the reduced replicator dynamics on \(S_3\) for \(k=0\), \(0.25\), \(0.55\), and \(1.9\), with \(d=0.55\) and \(\beta=0.45\). The case \(k=0\) represents the frictionless benchmark, in which the \(C\)--\(V\) edge forms a continuum of nonhyperbolic equilibria rather than an isolated attractor. Marker conventions follow Fig.~\ref{fig:d_gradient}.}
		\label{fig:k_gradient}
	\end{figure*}
	
	The contract cost determines whether contract-first cooperation can compensate for the cost of maintaining the deposit institution. To examine this viability constraint, we fix \(d=0.55\) and \(\beta=0.45\) and vary \(k\) from the frictionless benchmark to a value above the invasion threshold. At the full-defection equilibrium, the eigenvalue associated with invasion by a rare contract-first cooperator is
	\[
	\lambda_V=a-k+dn.
	\]
	Setting \(\lambda_V=0\) gives the critical contract cost
	\[
	k_c=a+dn.
	\]
	Under the present parameter values,
	\[
	k_c=-0.4+0.55\times4=1.8.
	\]
	Thus, \(D\) is locally asymptotically stable when \(k>k_c\). 
	
	Figure~\ref{fig:k_gradient} shows the corresponding phase portraits. When \(k=0\), ordinary and contract-first cooperators have identical payoffs along the defect-free \(C\)--\(V\) edge. This edge therefore forms a continuum of nonhyperbolic equilibria rather than an isolated attractor. The dynamics are neutral along the edge, so the limiting equilibrium depends on the initial condition. For the displayed initial states with \(z>0\), the trajectories converge to the cooperative edge, whereas initial states on the invariant \(C\)--\(D\) edge converge to \(D\). Under these parameter values, \(D\) is a saddle with eigenvalues
	\[
	a=-0.4,
	\qquad
	a-k+dn=1.8.
	\]
	
	When \(k=0.25\), the system possesses a locally asymptotically stable interior coexistence equilibrium. Increasing the contract cost to \(k=0.55\) preserves local stability but shifts the equilibrium toward the defection vertex. The corresponding equilibrium coordinates and Jacobian eigenvalues are
	\[
	\begin{array}{c|ccc|c}
		k & \text{share of }C & \text{share of }D & \text{share of }V & \text{eigenvalues of }J_*\\
		\hline
		0.25 & 0.5090 & 0.2705 & 0.2205 & -0.0589 \pm 0.1960\,\mathrm{i}\\
		0.55 & 0.3263 & 0.4930 & 0.1807 & -0.1002 \pm 0.2610\,\mathrm{i}
	\end{array}
	\]
	As \(k\) increases from \(0.25\) to \(0.55\), the equilibrium frequency of defectors increases from \(y^*=0.2705\) to \(y^*=0.4930\), while the frequency of contract-first cooperators decreases. Thus, within this parameter region, a higher contract cost weakens institutional cooperation and enlarges the defector component of the interior equilibrium.
	
	When \(k=1.9\), the condition \(k>k_c=1.8\) is satisfied. The two eigenvalues at the full-defection equilibrium are
	\[
	a=-0.4,
	\qquad
	a-k+dn=-0.1.
	\]
	Therefore, \(D\) is locally asymptotically stable. The displayed trajectories converge to \(D\), indicating that a sufficiently large contract cost removes the invasion advantage of contract-first cooperators and restores full defection as the attracting state for the initial conditions considered.
	
	The contract cost therefore acts as a viability constraint on the deposit institution. Moderate values of \(k\) are compatible with stable interior coexistence in the parameter region examined, whereas \(k>k_c\) prevents a rare contract-first cooperator from invading the full-defection equilibrium. The condition \(k<k_c\) is only an invasion condition and does not guarantee by itself the existence or local stability of an interior equilibrium, which depends on the full payoff structure. The redistribution coefficient affects the location and stability of interior equilibria without changing the invasion threshold at full defection.
	
	\subsection{Effect of the redistribution coefficient}
	
	\begin{figure*}[htbp]
		\centering
		\includegraphics[width=\textwidth]{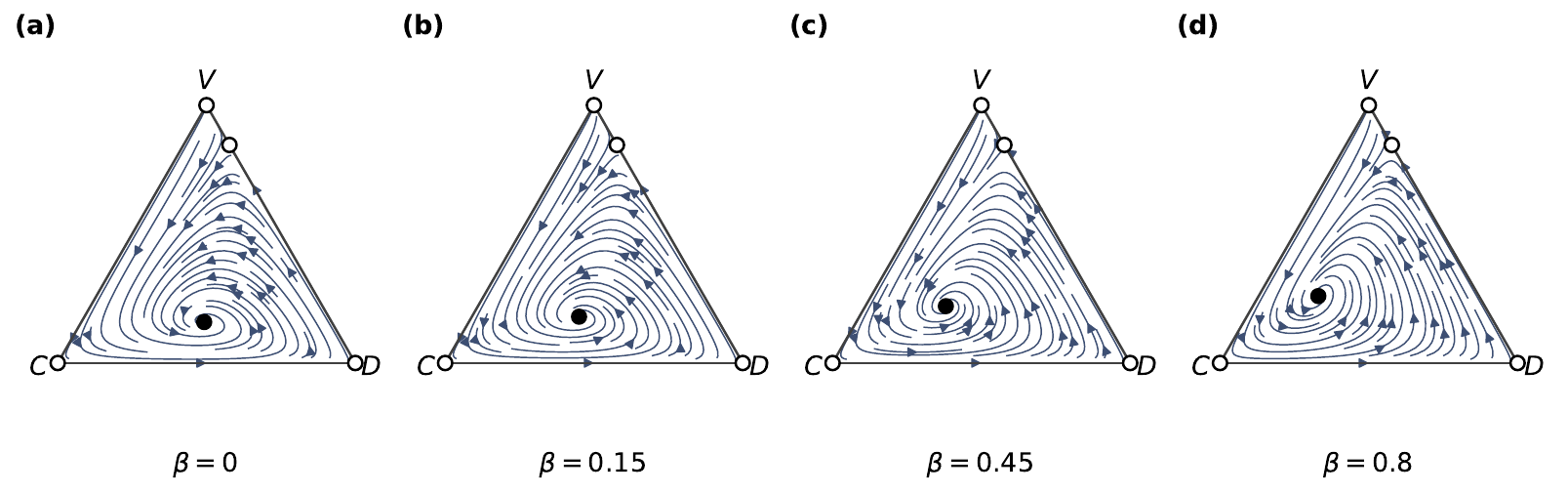}
		\caption{\textbf{Reserving a larger share of forfeited deposits for contract-first cooperators shifts the stable interior equilibrium toward the cooperative edge and reduces its defector component for the reported parameters.} Phase portraits of the reduced replicator dynamics on \(S_3\) for \(\beta=0\), \(0.15\), \(0.45\), and \(0.80\), with \(d=0.55\) and \(k=0.25\). The case \(\beta=0\) represents the benchmark in which no forfeited deposits are reserved exclusively for \(V\). Marker conventions follow Fig.~\ref{fig:d_gradient}.}
		\label{fig:beta_gradient}
	\end{figure*}
	
	We next vary \(\beta\) while holding \(d=0.55\) and \(k=0.25\) fixed. The parameter \(\beta\) determines how the forfeited deposits are divided between the pool shared by all compliant contributors and the pool reserved for contract-first cooperators. Unlike \(d\) and \(k\), \(\beta\) does not affect the invasion threshold at full defection because
	\[
	\left.B\right|_{x=z=0}
	=
	a-k+d\big[(1-\beta)n+\beta n\big]
	=
	a-k+dn.
	\]
	Nor does \(\beta\) alter the location of the \(D\)--\(V\) boundary branch, because every proper contributor on this edge uses strategy \(V\). Instead, its effects appear in the transverse eigenvalue \(\lambda_x\) and in the location and local stability of the interior equilibria.
	
	Figure~\ref{fig:beta_gradient} presents the corresponding phase portraits. When \(\beta=0\), all forfeited deposits are distributed through the pool shared by ordinary and contract-first cooperators, and no exclusive transfer is allocated to \(V\). Nevertheless, the system possesses a locally asymptotically stable interior equilibrium. As \(\beta\) increases, a larger share of the fixed redistribution budget is reserved for contract-first cooperators. For the parameter values considered here, the stable interior equilibrium moves toward the cooperative edge and its defector component decreases:
	\[
	\begin{array}{c|ccc}
		\beta & \text{share of }C & \text{share of }D & \text{share of }V\\
		\hline
		0    & 0.4284 & 0.4128 & 0.1588\\
		0.15 & 0.4603 & 0.3601 & 0.1796\\
		0.45 & 0.5090 & 0.2705 & 0.2205\\
		0.80 & 0.5399 & 0.2005 & 0.2595
	\end{array}
	\]
	Before rounding to four decimal places, all tabulated equilibria satisfy
	\[
	|A(x^*,z^*)|<10^{-10},
	\qquad
	|B(x^*,z^*)|<10^{-10}.
	\]
	Thus, within the sampled parameter region, increasing \(\beta\) is associated with a lower equilibrium frequency of defectors and a higher combined frequency of the two cooperative strategies. At \(\beta=1\), all forfeited deposits are reserved exclusively for contract-first cooperators, so unconditional cooperators receive no transfer from the compliant-contributor account. On the \(D\)--\(V\) boundary, the transverse eigenvalue reduces to \(\lambda_x=a+z^*T\), because the term proportional to \(1-\beta\) vanishes. Thus, the sign of \(a+z^*T\) determines whether a rare unconditional cooperator can invade the boundary equilibrium. As shown in Fig. 7(b), interior coexistence remains possible in part of the sampled parameter region, although its existence and local stability depend on the remaining parameter values.

	The preceding numerical pattern does not imply that every outcome
	varies monotonically with \(\beta\). This parameter only determines
	how a fixed amount of forfeited deposits is divided between the two
	redistribution accounts; it does not alter the total resources
	available in the game.
	
	Because the location of the \(D\)--\(V\) boundary equilibrium is
	independent of \(\beta\), differentiating its transverse eigenvalue
	while holding \(z^*\) fixed gives
	\[
	\frac{\partial\lambda_x}{\partial\beta}
	=
	-d\,\Omega(0,1-z^*,z^*).
	\]
	Using the polynomial representation of \(h\), the redistribution term
	on this boundary can be expressed as
	\[
	\begin{aligned}
		\Omega(0,1-z^*,z^*)
		&=
		(1-z^*)h(z^*)-n(1-z^*)^n\\
		&=
		\sum_{q=1}^{n-1}
		\left[
		(1-z^*)^q-(1-z^*)^n
		\right].
	\end{aligned}
	\]
	For \(0<z^*<1\), every summand in the last expression is positive.
	Therefore,
	\[
	\Omega(0,1-z^*,z^*)>0
	\quad\text{and}\quad
	\frac{\partial\lambda_x}{\partial\beta}<0.
	\]
	At the two boundary endpoints, \(z^*=0\) or \(z^*=1\), the
	redistribution term vanishes and the derivative is zero. Hence,
	increasing \(\beta\) reduces the invasion fitness of a rare
	unconditional cooperator and strengthens the local resistance of the
	\(D\)--\(V\) equilibrium to transverse invasion.
	
	Once the attracting equilibrium lies in the interior, the numerical results show that increasing \(\beta\) shifts the equilibrium toward the cooperative edge for the selected values of \(d\) and \(k\). These two effects concern different equilibrium classes and should not be interpreted as a universal monotonic prediction for the entire system. Outside the parameter region examined here, the position of an interior equilibrium and the geometry of its basin of attraction may respond differently, requiring additional continuation or basin-stability analysis.
	
	\subsection{Continuation, boundary--interior bifurcation, and robustness}
		\begin{figure*}[htbp]
		\centering
		\includegraphics[width=0.8\textwidth]{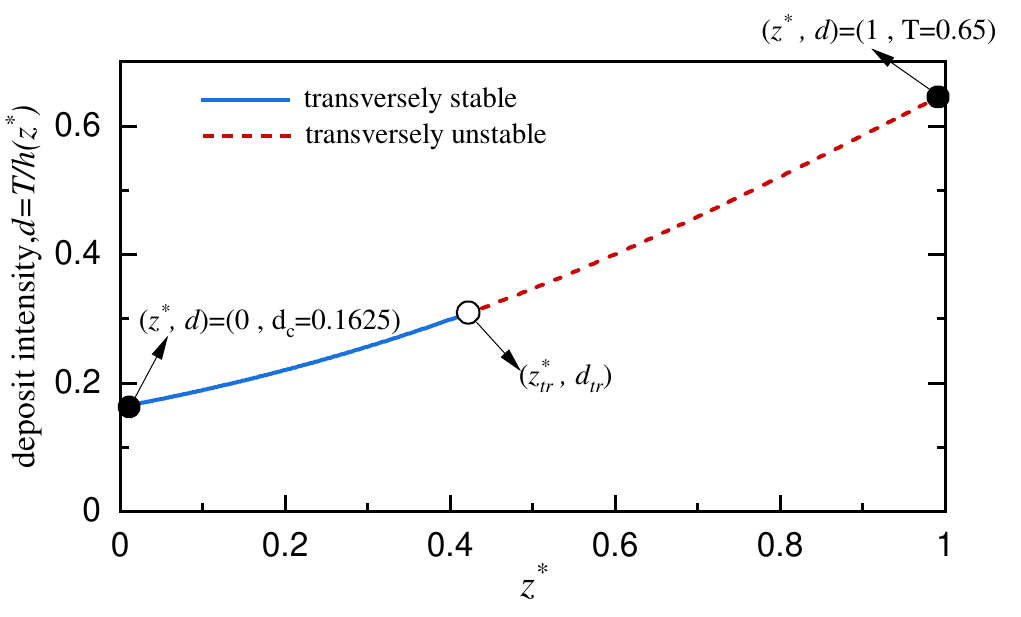}
		\caption{\textbf{The \(D\)--\(V\) boundary branch emerges from full defection through a transcritical bifurcation at \(d_c\) and exchanges transverse stability with the interior branch at \((z_{\mathrm{tr}}^*,d_{\mathrm{tr}})\).} Continuation of the nontrivial \(D\)--\(V\) boundary equilibrium in the \((z^*,d)\) plane for \(k=0.25\) and \(\beta=0.45\). The location of the branch is independent of \(\beta\). Solid and dashed segments denote transverse stability and instability in the full simplex, respectively, while every nontrivial point on the branch is stable along the \(D\)--\(V\) edge. The branch meets \(D\) at \((0,d_c)\) and reaches \(V\) at \((1,T)\). The crossing satisfies \(\lambda_x=0\) and coincides with the emergence of the interior branch shown in Fig.~\ref{fig:interior_branch}. Crosses mark the cases \(d=0.25\) and \(d=0.4\) shown in Fig.~\ref{fig:d_gradient}.}
		\label{fig:dv_bifurcation}
	\end{figure*}
	
	The preceding parameter sweeps can be understood more clearly through the geometry of the equilibrium branches. The analytical results show that the \(D\)--\(V\) branch emerges from full defection at \(d_c\), remains stable along the invariant edge, and may subsequently lose stability in the transverse \(C\) direction. To locate this transverse stability loss and determine whether it gives rise to a viable interior state, we continue both the boundary and interior equilibrium branches as the deposit intensity varies. This continuation describes the organization of equilibria in parameter space. This does not imply that an individual trajectory must pass successively through the vertex, the boundary, and the interior.

	To determine where the \(D\)--\(V\) boundary equilibrium loses transverse stability, we fix \(k=0.25\) and \(\beta=0.45\) and continue the boundary equilibrium as \(d\) varies. The resulting branch is shown in Fig.~\ref{fig:dv_bifurcation}. Let \((z_{\mathrm{tr}}^*,d_{\mathrm{tr}})\) denote the critical point at which the transverse eigenvalue changes sign. This point is determined by the simultaneous conditions
	\[
	d_{\mathrm{tr}}h(z_{\mathrm{tr}}^*)=T,
	\qquad
	\lambda_x(z_{\mathrm{tr}}^*,d_{\mathrm{tr}})=0.
	\]
	The first condition places the equilibrium on the \(D\)--\(V\) boundary branch, while the second indicates that unconditional cooperators are neutrally stable to invasion. Because these equations do not admit a closed-form solution, the crossing is located numerically. Under the baseline parameter values,
	\[
	z_{\mathrm{tr}}^*\approx0.4148,
	\qquad
	d_{\mathrm{tr}}\approx0.3054.
	\]
	The boundary equilibrium is locally asymptotically stable in the full simplex when
	\[
	d_c<d<d_{\mathrm{tr}},
	\]
	because both its tangential and transverse eigenvalues are negative. It remains stable along the \(D\)--\(V\) edge but becomes transversely unstable when
	\[
	d_{\mathrm{tr}}<d<T.
	\]
	
	A positive transverse eigenvalue shows that unconditional cooperators can invade the boundary equilibrium, but this condition alone does not establish the existence or stability of an interior equilibrium. To classify the crossing, define
	\[
	\mu=d-d_{\mathrm{tr}}
	\]
	and let \(u\) measure displacement in the ordinary-cooperator direction after shifting the \(z\)-coordinate to the continuing \(D\)--\(V\) branch. A center-manifold reduction gives
	\begin{equation}
		\dot u
		=
		u\left[
		\alpha\mu+bu
		+O\!\left(\mu^2,\mu u,u^2\right)
		\right],
		\label{eq:boundary-interior-normal-form}
	\end{equation}
	where the baseline parameter values yield
	\[
	\alpha\approx1.5531>0,
	\qquad
	b\approx-0.4455<0.
	\]
	Besides the persistent boundary solution \(u=0\), the reduced equation has the nontrivial branch
	\[
	u_*(\mu)
	=
	-\frac{\alpha}{b}\mu+O(\mu^2)
	\approx
	3.4862\mu+O(\mu^2).
	\]
	Since \(-\alpha/b>0\), this branch enters the admissible simplex for \(\mu>0\). The leading center eigenvalue of the interior branch has the opposite sign to the transverse eigenvalue of the boundary branch, while the tangential eigenvalue remains negative. The two branches therefore exchange transverse stability through a transcritical boundary--interior bifurcation. The coefficient formulas and their derivation are provided in~\ref{app:boundary-interior-bifurcation}.
		\begin{figure*}[htbp]
		\centering
		\includegraphics[width=0.8\textwidth]{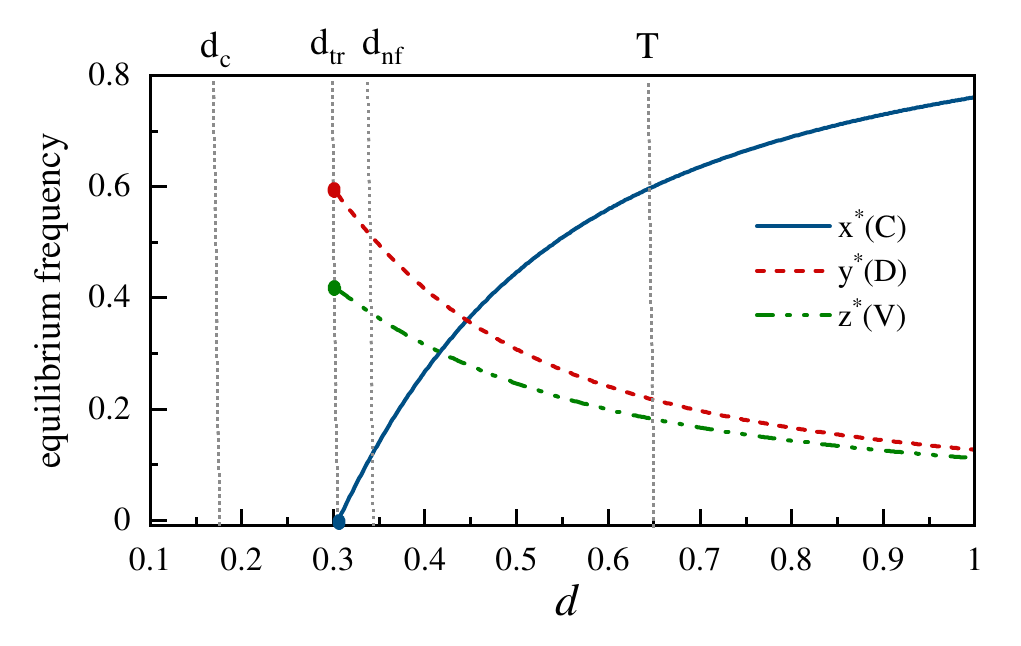}
		\caption{\textbf{The interior three-strategy branch emerges at the transverse crossing and remains locally asymptotically stable beyond the endpoint of the boundary branch.} Continuation of the interior equilibrium frequencies \((x^*,y^*,z^*)\) as functions of \(d\) for \(k=0.25\) and \(\beta=0.45\). The interior branch meets the \(D\)--\(V\) boundary at \(d_{\mathrm{tr}}\approx0.3054\) and persists beyond \(T=0.65\), where the boundary branch terminates. The vertical lines mark the full-defection threshold \(d_c=0.1625\), the boundary--interior crossing \(d_{\mathrm{tr}}\approx0.3054\), the node--focus threshold \(d_{\mathrm{nf}}\approx0.3418\), and the boundary endpoint \(T=0.65\).}
		\label{fig:interior_branch}
	\end{figure*}
		\begin{figure*}[htbp]
		\centering
		\includegraphics[width=\textwidth]{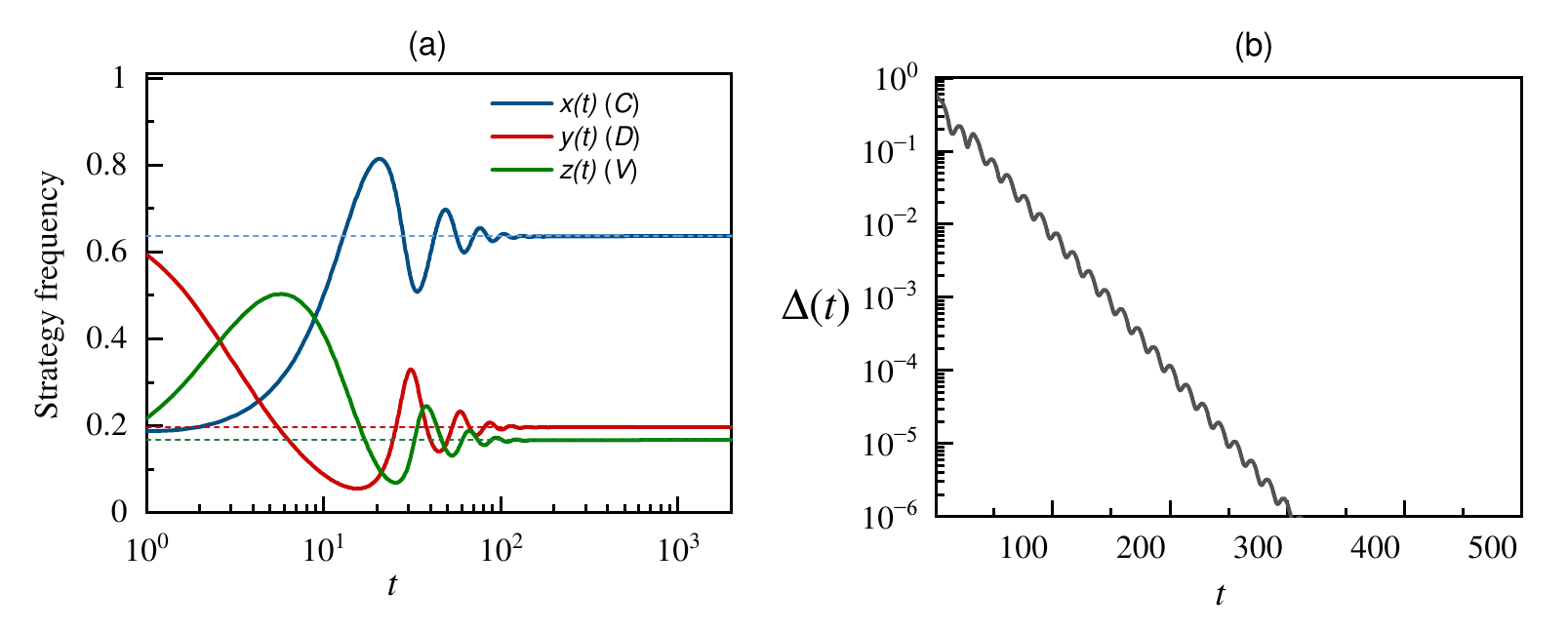}
		\caption{\textbf{Strategy frequencies converge to the stable focus through damped oscillations at the rate predicted by the Jacobian spectrum.} Time series for \(d=0.7\), \(k=0.25\), and \(\beta=0.45\), initialized by \(x(0)=0.2\), \(y(0)=0.7\), and \(z(0)=0.1\). Panel (a) shows the frequencies of \(C\), \(D\), and \(V\) over time, with dotted horizontal lines at the equilibrium levels \(x^*=0.636\), \(y^*=0.1971\), and \(z^*=0.167\). Panel (b) shows the Euclidean distance \(\Delta(t)=\lVert(x(t),y(t),z(t))-(x^*,y^*,z^*)\rVert_2\) from the equilibrium on a logarithmic scale. The approximately linear decline of the envelope is consistent with the real part \(-0.0431\) of the Jacobian eigenvalues \(-0.0431\pm0.2269\,\mathrm{i}\).}
		\label{fig:time_series}
	\end{figure*}
	To distinguish monotonic from oscillatory convergence along the interior branch, we also examine the Jacobian discriminant
	\[
	\Delta_*(d)
	=
	\operatorname{tr}(J_*)^2-4\det(J_*).
	\]
	We denote by \(d_{\mathrm{nf}}\) the deposit intensity at which
	\[
	\Delta_*(d_{\mathrm{nf}})=0.
	\]
	This value marks the node--focus transition of the interior equilibrium. It does not represent a loss of local asymptotic stability.

	To trace the composition and stability of the interior equilibrium beyond the boundary--interior crossing, we continue the interior branch in \(d\) while keeping \(k=0.25\) and \(\beta=0.45\) fixed. The resulting equilibrium frequencies are shown in Fig.~\ref{fig:interior_branch}. The interior branch meets the boundary equilibrium at \(d_{\mathrm{tr}}\) and satisfies \(x^*>0\) immediately above the crossing. For example, at \(d=0.31\),
	\[
	x^*\approx0.0158,\qquad y^*\approx0.5752,\qquad z^*\approx0.409,
	\]
	which lies close to the corresponding boundary state
	\[
	x^*=0,\qquad y^*\approx0.5852,\qquad z^*\approx0.4148.
	\]
	This proximity is consistent with the local center-manifold prediction that the ordinary-cooperator frequency grows linearly with \(d-d_{\mathrm{tr}}\) near the crossing.
	
	The interior branch remains locally asymptotically stable beyond \(T=0.65\), where the \(D\)--\(V\) boundary branch terminates. Along the reported continuation path, increasing \(d\) raises \(x^*\) while reducing both \(y^*\) and \(z^*\). A larger deposit strengthens the disadvantage of defection and therefore reduces the equilibrium frequency of defectors. At the same time, fewer defectors generate fewer forfeited deposits, which reduces the redistributive return received by contract-first cooperators. Unconditional cooperators consequently gain a relative advantage because they contribute to the public good without bearing the contract cost. This composition change is specific to the parameter path considered here and should not be interpreted as a universal monotonic relationship.
	
	The node--focus threshold is located at
	\[
	d_{\mathrm{nf}}\approx0.3418,
	\qquad
	(x_{\mathrm{nf}},y_{\mathrm{nf}},z_{\mathrm{nf}})
	\approx(0.1169,\,0.5109,\,0.3721),
	\]
	where the Jacobian has a repeated eigenvalue of approximately
	\[
	\lambda_1=\lambda_2\approx-0.1059.
	\]
	For
	\[
	d_{\mathrm{tr}}<d<d_{\mathrm{nf}},
	\]
	the discriminant satisfies \(\Delta_*(d)>0\), so the two eigenvalues are real and negative. The interior equilibrium is therefore a stable node, and nearby trajectories approach it without local oscillations. At \(d=d_{\mathrm{nf}}\), the discriminant vanishes and the two eigenvalues coincide. For \(d>d_{\mathrm{nf}}\) along the computed branch, \(\Delta_*(d)<0\), so the eigenvalues form a complex-conjugate pair with negative real parts. The equilibrium then becomes a stable focus, and nearby trajectories converge through damped oscillations. Local asymptotic stability is preserved across \(d_{\mathrm{nf}}\); only the mode of convergence changes.
	
	At \(d=0.7\), the interior equilibrium and its Jacobian spectrum are
	\begin{equation}
		\begin{aligned}
			x^*&\approx0.636,\qquad y^*\approx0.1971,\qquad z^*\approx0.167,\\
			\sigma(J_*)&\approx-0.0431\pm0.2269\,\mathrm{i}.
		\end{aligned}
		\label{eq:d070-stable-focus}
	\end{equation}
	The negative real part determines the asymptotic rate at which perturbations decay, whereas the nonzero imaginary part generates the oscillatory component. Hence, nearby trajectories are expected to approach \(E_*\) through damped oscillations with an asymptotic envelope proportional to \(e^{-0.0431t}\).
	
	\begin{figure*}[htbp]
	\centering
	\includegraphics[width=\textwidth]{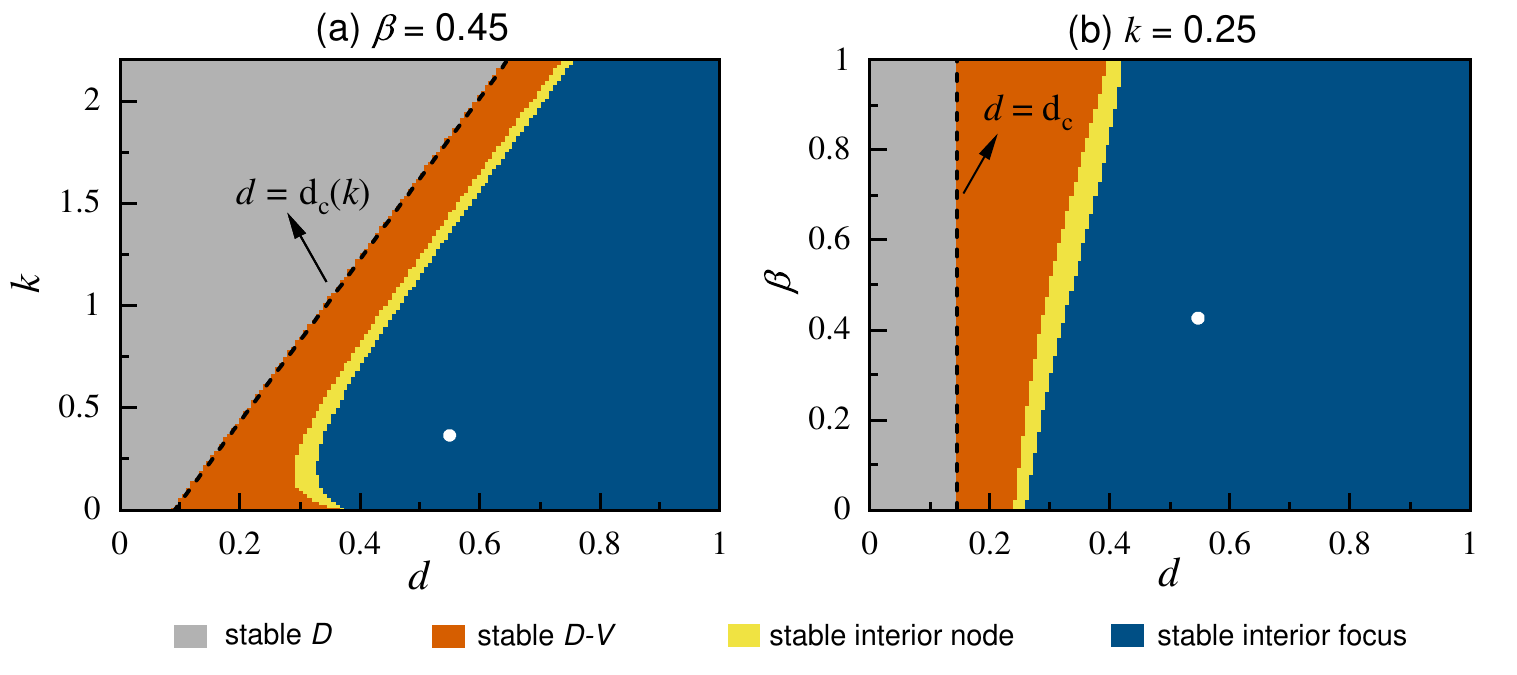}
	\caption{\textbf{The coexistence regimes persist under simultaneous variation of the institutional parameters, while the full-defection threshold depends only on the deposit intensity and contract cost.} Two-parameter local-stability maps for \(N=5\), \(r=3\), and \(c=1\). Panel~(a) shows the \((d,k)\) plane at \(\beta=0.45\), while panel~(b) shows the \((d,\beta)\) plane at \(k=0.25\). Colors identify the locally stable equilibrium detected at each sampled point, including full defection \(D\), \(D\)--\(V\) boundary coexistence, a stable interior node, and a stable interior focus. Dashed lines indicate the full-defection threshold \(d=d_c\), and white dots mark the baseline point \((d,k,\beta)=(0.55,0.25,0.45)\). The maps classify local stability on the sampled grids. They do not measure attraction-basin areas or exclude the possibility of multistability.}
	\label{fig:parameter-map}
\end{figure*}

	To verify the convergence mode predicted by the Jacobian spectrum, we fix \(d=0.7\), \(k=0.25\), and \(\beta=0.45\) and integrate the dynamics from
	\[
	x(0)=0.2,\qquad y(0)=0.7,\qquad z(0)=0.1.
	\]
	The resulting time series are shown in Fig.~\ref{fig:time_series}. The three strategy frequencies initially overshoot their equilibrium levels and subsequently converge to the stable focus through oscillations of decreasing amplitude. Figure~\ref{fig:time_series}(b) reports the Euclidean distance
	\[
	\Delta(t)
	=
	\left\lVert
	(x(t),y(t),z(t))-E_*
	\right\rVert_2.
	\]
	Its approximately linear declining envelope on the logarithmic scale, together with small oscillatory deviations, is consistent with
	\[
	\Delta(t)
	=
	O\!\left(e^{-0.0431t}\right).
	\]
	The time-series calculation therefore provides an independent numerical check of the local Jacobian classification for the selected initial condition. It does not establish global convergence from every initial condition in the simplex.
	
	The one-parameter continuation characterizes the transition sequence along a selected path. To determine whether the equilibrium regimes persist when the institutional parameters vary simultaneously, we next classify locally stable equilibria across the \((d,k)\) and \((d,\beta)\) parameter planes.

	To assess the robustness of the continuation results, we vary two institutional parameters simultaneously while holding the remaining parameters fixed. Figure~\ref{fig:parameter-map}(a) presents the local-stability map in the \((d,k)\) plane at \(\beta=0.45\). Increasing \(k\) raises the deposit intensity required to destabilize full defection and compresses the parameter region supporting coexistence. Nevertheless, sufficiently large deposits support a locally stable interior equilibrium across a substantial range of contract costs.
	
	Figure~\ref{fig:parameter-map}(b) presents the corresponding map in the \((d,\beta)\) plane at \(k=0.25\). The full-defection threshold remains unchanged as \(\beta\) varies, consistent with the analytical result that
	\[
	\left.B\right|_{x=z=0}=a-k+dn
	\]
	is independent of the redistribution coefficient. By contrast, the boundary--interior and node--focus transition curves vary with \(\beta\), because redistribution affects both the transverse invasion fitness and the Jacobian of the interior equilibrium. The two maps therefore confirm the distinct roles of the institutional parameters beyond the baseline continuation, while providing local rather than global stability classifications.
	
	Taken together, the continuation and robustness analyses reveal an ordered sequence from a stable vertex to a stable boundary equilibrium and then to a stable interior equilibrium. Below \(d_c\), full defection resists invasion by both cooperative strategies. When \(d\) exceeds \(d_c\), contract-first cooperators invade and establish a \(D\)--\(V\) boundary branch that is stable along the invariant edge. At \(d_{\mathrm{tr}}\), this branch loses transverse stability and exchanges stability with an interior three-strategy branch. At \(d_{\mathrm{nf}}\), the interior equilibrium remains stable but changes from a node to a focus, so the local approach changes from nonoscillatory to oscillatory convergence. Cooperation is therefore sustained through an evolving coexistence of strategic roles rather than through the fixation of either cooperative strategy.

	\section{Conclusion}
	\label{sec:conclusion}

This study introduced an ex-ante deposit contract into a public goods game with unconditional cooperators, defectors, and contract-first cooperators. Once activated by a contract-first cooperator, the institution requires all group members to post a refundable deposit before contributing to the public good. Compliant contributors recover their deposits, whereas defectors forfeit theirs. The forfeited funds are redistributed within the group, making the redistribution internally budget-balanced. The institution itself is not costless, however, because contract-first cooperators still bear the institutional cost \(k\). Along the baseline parameter path, increasing the deposit intensity produces two successive transcritical bifurcations. Full defection first gives way to a stable \(D\)--\(V\) boundary equilibrium, followed by stable interior coexistence among all three strategies. The threshold at which full defection loses stability is derived analytically, while the boundary--interior transition is established for the selected parameter path through numerical continuation and center-manifold analysis. The deposit intensity governs the destabilization of full defection, the contract cost constrains institutional viability, and the redistribution share alters the equilibrium composition without changing the invasion threshold at full defection. Interior coexistence is maintained through a frequency-dependent balance among the three strategies. Deposits forfeited by defectors provide redistributive benefits to contract-first cooperators, but these benefits diminish as defection becomes less common. Unconditional cooperators then gain a relative advantage because they contribute without bearing the contract cost. This shifting balance supports the coexistence of all three strategies in the parameter region examined. Finally, a higher level of cooperation does not necessarily imply greater social welfare. Under the present assumptions, forfeited deposits are internal transfers, whereas \(k\) represents a real institutional loss. Welfare therefore improves only when the additional benefits from public-good production exceed this cost.

	Research on ex-ante commitment within the broader literature on punishment and institutional enforcement has mainly followed two approaches. One approach relies on prior agreements that bind players to future contributions and require compensation after a breach, while the other requires players to support a punishment institution before the public goods interaction~\citep{han2013good,han2015avoiding,garcia2019evolution}. Although both approaches move coordination to the ex-ante stage, the commitment and its enforcement remain institutionally separate. Prior agreements still require a compensation rule to be implemented after noncompliance, whereas punishment institutions must be financed and maintained by their supporters. Consequently, the credibility and cost of enforcement depend on an additional institutional arrangement, which may reproduce the second-order free-rider problem associated with costly punishment~\citep{Heckathorn1989,Sigmund2007,szolnoki2017second}. By contrast, the deposit contract makes the pledged asset itself the instrument of enforcement. Posting the deposit establishes the commitment, compliance leads to its return, and defection leads to its forfeiture. The forfeited resources then remain within the population and finance transfers to compliant participants, rather than requiring punishers to provide sanctioning funds after defection has occurred. At the same time, the mechanism does not eliminate the cost of institutional provision, because contract-first cooperators still bear the cost of establishing and maintaining the contract. Instead, it separates this institutional cost from the resources used to deter defection and compensate compliance. This integration of commitment and enforcement also produces a distinctive evolutionary outcome. Cooperation does not depend on the fixation of a single commitment or punishment strategy. Instead, it is maintained through an ordered transition from full defection to \(D\)--\(V\) coexistence and, eventually, to locally stable coexistence of all three strategies. This outcome arises from frequency-dependent feedback. Defectors generate forfeited deposits that support contract-first cooperators, but this redistributive benefit weakens as defection declines. Unconditional cooperators then gain a relative advantage because they avoid the contract cost. In the parameter region examined, this feedback maintains coexistence between the two cooperative strategies.The two thresholds therefore reveal how increasing the intensity of a single institution can first establish a viable enforcement role and then support a broader division of cooperative roles. Accordingly, the results also refine the design logic of deposit-based governance on platforms, in supply chains, and within organizations. Increasing the deposit intensity can destabilize full defection only when the cost of maintaining the contract remains sustainable, while the redistribution rule can be adjusted to balance incentives among compliant participants without changing the local threshold at which full defection loses stability. 
		
Nevertheless, these conclusions remain conditional on several simplifying assumptions. Because the analysis establishes local rather than global stability, it does not determine the relative sizes of the attraction basins or whether different long-run outcomes may coexist under the same parameter values. Basin-stability analysis could therefore clarify how strongly the success of the deposit institution depends on the initial population composition. Moreover, the assumption of an infinite and well-mixed population excludes demographic noise, repeated local interactions, and structural heterogeneity. Finite population and network extensions would help determine whether stochasticity and spatial structure shift the two bifurcation thresholds or support different equilibrium compositions. The institutional environment is also idealized by assuming perfect identification of defectors, complete enforcement of forfeiture, compulsory participation once the contract is activated, and no opportunity cost for refunded deposits. Introducing detection errors, partial forfeiture, voluntary entry and exit, and capital costs would consequently reveal how much institutional friction the mechanism can tolerate. Finally, the deposit intensity, contract cost, and redistribution share are treated as externally specified design parameters. Allowing these institutional features to coevolve with individual strategies would extend the analysis from the operation of a given deposit contract to the processes through which such an institution emerges, adapts, and persists.

	\appendix
	
\section{Redistribution identities}
\label{app:redistribution-identities}

Let \(n=N-1\). We first establish a binomial identity used throughout
this appendix. For \(Q\sim\operatorname{Bin}(s,p)\), where \(s\geq0\)
and \(0<p\leq1\), define
\[
S_s(p)
:=
\mathbb{E}\left[\frac{1}{Q+1}\right].
\]
By the probability mass function of \(Q\),
\[
S_s(p)
=
\sum_{q=0}^{s}
\binom{s}{q}
p^q(1-p)^{s-q}
\frac{1}{q+1}.
\]
Using
\[
\frac{1}{q+1}\binom{s}{q}
=
\frac{1}{s+1}\binom{s+1}{q+1},
\]
and setting \(\ell=q+1\), we obtain
\[
\begin{aligned}
	S_s(p)
	&=
	\frac{1}{(s+1)p}
	\sum_{\ell=1}^{s+1}
	\binom{s+1}{\ell}
	p^\ell(1-p)^{s+1-\ell}\\
	&=
	\frac{1-(1-p)^{s+1}}{(s+1)p},
\end{aligned}
\]
where the second equality follows from the binomial theorem. At \(p=0\),
the original sum gives \(S_s(0)=1\), which agrees with the continuous
limit of the closed-form expression.

We first consider redistribution to a focal contract-first cooperator.
Let \(j\) denote the number of defectors among its \(n\) co-players.
Under random matching,
\[
j\sim\operatorname{Bin}(n,y).
\]
If \(j\) co-players are defectors, the number of compliant contributors,
including the focal \(V\)-player, is \(n-j+1\). The focal player's share
from the compliant-contributor account is therefore proportional to
\[
\frac{j}{n-j+1}.
\]
Since
\[
\frac{j}{n-j+1}
=
\frac{n+1}{n-j+1}-1,
\]
we have
\[
\mathbb{E}\left[\frac{j}{n-j+1}\right]
=
(n+1)\mathbb{E}\left[\frac{1}{n-j+1}\right]-1.
\]
Define \(U=n-j\). Because \(j\sim\operatorname{Bin}(n,y)\),
\[
U\sim\operatorname{Bin}(n,1-y).
\]
The preceding identity with \(s=n\) and \(p=1-y\) then gives
\[
\mathbb{E}\left[\frac{1}{U+1}\right]
=
S_n(1-y)
=
\frac{1-y^{n+1}}{(n+1)(1-y)},
\qquad 0\leq y<1.
\]
Consequently,
\[
\begin{aligned}
	\mathbb{E}\left[\frac{j}{n-j+1}\right]
	&=
	(n+1)S_n(1-y)-1\\
	&=
	\frac{1-y^{n+1}}{1-y}-1\\
	&=
	\frac{y(1-y^n)}{1-y}\\
	&=
	\Phi(y),
	\qquad 0\leq y<1.
\end{aligned}
\]
When \(y=1\), all \(n\) co-players are defectors, so the ratio equals
\(n\). Hence,\(\Phi(1)=n,\)and \(\Phi\) is well defined on \(0\leq y\leq1\).

We next consider the account reserved for contract-first cooperators.
For a focal \(V\)-player, let \(j\) and \(m\) denote the numbers of
defectors and \(V\)-players, respectively, among its \(n\) co-players.
Since the focal player also shares this account, its redistribution ratio
is \(\frac{j}{m+1}.\) To evaluate its expectation, let \(D_\ell\) indicate whether co-player
\(\ell\) is a defector. Then \(
j=\sum_{\ell=1}^{n}D_\ell,\)and therefore
\[
\mathbb{E}\left[\frac{j}{m+1}\right]
=
\sum_{\ell=1}^{n}
\mathbb{E}\left[\frac{D_\ell}{m+1}\right].
\]
Conditional on \(D_\ell=1\), co-player \(\ell\) cannot be a \(V\)-player.
Let \(M_{-\ell}\) denote the number of \(V\)-players among the remaining
\(n-1\) co-players. Random matching implies
\[
M_{-\ell}\sim\operatorname{Bin}(n-1,z).
\]
Because \(\Pr(D_\ell=1)=y\), exchangeability gives
\[
\begin{aligned}
	\mathbb{E}\left[\frac{j}{m+1}\right]
	&=
	\sum_{\ell=1}^{n}
	y\,
	\mathbb{E}\left[\frac{1}{M_{-\ell}+1}\right]\\
	&=
	ny\,S_{n-1}(z).
\end{aligned}
\]
For \(z>0\), the binomial identity yields
\[
S_{n-1}(z)
=
\frac{1-(1-z)^n}{nz}.
\]
It follows that
\[
\begin{aligned}
	\mathbb{E}\left[\frac{j}{m+1}\right]
	&=
	ny\frac{1-(1-z)^n}{nz}\\
	&=
	y\frac{1-(1-z)^n}{z}\\
	&=
	yh(z)\\
	&=
	\Gamma(y,z),
\end{aligned}
\]
where
\[
h(z)
=
\frac{1-(1-z)^n}{z}
=
\sum_{q=0}^{n-1}(1-z)^q.
\]

At \(z=0\), no \(V\)-player occurs among the co-players, so \(m=0\)
with probability one. Therefore,
\[
\mathbb{E}\left[\frac{j}{m+1}\right]
=
\mathbb{E}[j]
=
ny.
\]
This agrees with the polynomial representation because \(h(0)=n\).
Thus,
\[
\Gamma(y,0)=yh(0)=ny,
\]
and \(\Gamma\) is well defined on the entire closed population simplex.

\section{Differential identities and general Jacobian}
\label{app:stability}

\subsection{Derivatives of the payoff differences}
\label{app:payoff-derivatives}

We work with the reduced coordinates \((x,z)\) and use
\(y\equiv1-x-z\) throughout this appendix. For convenience, write
\[
\widetilde{\Omega}(x,z)
:=
\Omega(x,1-x-z,z).
\]
The functions \(H\), \(\Phi\), and \(h\) have already been defined in
the main text. Their derivatives can be written without finite sums as
\[
H'(z)=n(1-z)^{n-1},
\]
\[
\Phi'(y)
=
\begin{cases}
	\dfrac{1-(n+1)y^n+ny^{n+1}}{(1-y)^2},
	& 0\leq y<1,\\[8pt]
	\dfrac{n(n+1)}{2},
	& y=1,
\end{cases}
\]
and
\[
h'(z)
=
\begin{cases}
	\dfrac{zH'(z)-H(z)}{z^2},
	& 0<z\leq1,\\[8pt]
	-\dfrac{n(n-1)}{2},
	& z=0.
\end{cases}
\]
These boundary values follow by continuity from the corresponding
polynomial representations.

We next differentiate the redistribution term received by an
unconditional cooperator. As shown in ~\ref{app:redistribution-identities},
\[
\widetilde{\Omega}(x,z)
=
\Phi(y)
-
(1-z)^n
\Phi\left(\frac{y}{1-z}\right),
\qquad z<1.
\]
Introduce the local abbreviation
\[
u:=\frac{y}{1-z}.
\]
Because
\[
y_x=y_z=-1,
\qquad
u_x=-\frac{1}{1-z},
\qquad
u_z=-\frac{x}{(1-z)^2},
\]
direct differentiation gives
\[
\widetilde{\Omega}_x
=
-\Phi'(y)
+
(1-z)^{n-1}\Phi'(u)
\]
and
\[
\widetilde{\Omega}_z
=
-\Phi'(y)
+
n(1-z)^{n-1}\Phi(u)
+
x(1-z)^{n-2}\Phi'(u).
\]
Unlike the difference-quotient representation, these expressions
contain no division by \(x\). They therefore remain regular on the
boundary \(x=0\). Since \(u=1\) there,
\[
\widetilde{\Omega}_x(0,z)
=
-\Phi'(1-z)
+
\frac{n(n+1)}{2}(1-z)^{n-1},
\]
whereas
\[
\widetilde{\Omega}_z(0,z)
=
-\Phi'(1-z)
+
n^2(1-z)^{n-1}.
\]
At the pure-\(V\) vertex, the continuous limits are
\[
\widetilde{\Omega}_x(0,1)
=
\widetilde{\Omega}_z(0,1)
=
-1.
\]

Using \(\Gamma(y,z)=yh(z)\), the required derivatives of the two
payoff differences are
\begin{equation}
	\begin{aligned}
		A_x
		&=
		d(1-\beta)\widetilde{\Omega}_x,\\
		A_z
		&=
		dH'(z)
		+
		d(1-\beta)\widetilde{\Omega}_z,\\
		B_x
		&=
		-d(1-\beta)\Phi'(y)
		-\beta d h(z),\\
		B_z
		&=
		dH'(z)
		-d(1-\beta)\Phi'(y)
		+\beta d\bigl[yh'(z)-h(z)\bigr].
	\end{aligned}
	\label{eq:appendix-payoff-derivatives}
\end{equation}

\subsection{General Jacobian matrix}
\label{app:general-jacobian}

Differentiating the two-dimensional system in
Eq.~\eqref{eq:planar} with respect to the reduced coordinates
\((x,z)\) gives
\begin{equation}
	\begin{aligned}
		J_{11}
		&=
		(1-2x)A-zB
		+x\bigl[(1-x)A_x-zB_x\bigr],\\
		J_{12}
		&=
		x\bigl[(1-x)A_z-B-zB_z\bigr],\\
		J_{21}
		&=
		z\bigl[(1-z)B_x-A-xA_x\bigr],\\
		J_{22}
		&=
		(1-2z)B-xA
		+z\bigl[(1-z)B_z-xA_z\bigr].
	\end{aligned}
	\label{eq:appendix-general-Jacobian}
\end{equation}
Here, \(A\), \(B\), and their derivatives are evaluated at the common
state \((x,z)\). Substitution of
Eq.~\eqref{eq:appendix-payoff-derivatives} into
Eq.~\eqref{eq:appendix-general-Jacobian} gives the linearization at
any interior state. The corresponding boundary matrices follow from
the continuous values reported above.
	
	\section{Equilibrium structure and stability}
	\label{app:equilibrium-existence}
	
	\subsection{Vertex equilibria and the first stability transition}
	
	The frequency factors multiplying the replicator equations make each pure population state an equilibrium. Within the simplex, these states are specified by
	\[
C:\ x=1,y=0,z=0,
\]
\[
D:\  x=0,y=1,z=0,
\]
\[
V:\  x=0,y=0,z=1,
\]
	The simplex constraint sets the two unlisted coordinates to zero in each case, and all three states exist for every admissible parameter combination.
	
	\subsubsection{Pure \texorpdfstring{$C$ and $V$}{C and V} equilibria}
	\label{app:vertex-stability}
	
	At \(C\), substitution into the general Jacobian shows that \(J_C\) is upper triangular, with entries $(J_C)_{11}=-a$,$(J_C)_{12}=k-a$,$(J_C)_{21}=0$,$(J_C)_{22}=-k$.
	Its eigenvalues are the two diagonal entries, \(-a\) and \(-k\).
	
	As$-a	=	c-\frac{rc}{N}>0$,
	a rare defector has positive invasion fitness, making \(C\) unstable. At \(k=0\), the second eigenvalue is zero because ordinary and contract-first cooperators are neutral along the defect-free \(C\)--\(V\) edge.
	
	At \(V\), the Jacobian is lower triangular. Its entries are
	$
	(J_V)_{11}=k,
	(J_V)_{12}=0,
	(J_V)_{21}=-(a+d),
	(J_V)_{22}=T-d$, and the abbreviation \(T\) is $T=c+k-\frac{rc}{N}.$
	The eigenvalues are therefore \(k\) and \(T-d\). For \(k>0\), unconditional cooperators can invade \(V\), so the pure \(V\) state is unstable. At \(k=0\), the eigenvalue associated with the \(C\) direction is zero, and stability against defector invasion is controlled by \(T-d\).
	
	\subsubsection{Full defection}
	\label{app:defection-stability}
	
	At \(D\), evaluation of the auxiliary functions gives $\left.H(z)\right|_D = 0$,$\left.\Omega(x,y,z)\right|_D = 0 $,and  $\left.\Phi(y)\right|_D= \left.\Gamma(y,z)\right|_D = n.$
	The payoff differences at this vertex are therefore
	\[
	\left.A\right|_D=a,
	\qquad
	\left.B\right|_D=a-k+dn,
	\]
	so the general Jacobian becomes diagonal:
	\[
	J_D=\operatorname{diag}\!\left(a,a-k+dn\right),
	\]
	in agreement with Eq.~\eqref{eq:JD}. Since \(a<0\), only the second eigenvalue can change stability. Its zero occurs at
	\[
	d_c
	=
	\frac{c+k-\frac{rc}{N}}{N-1},
	\]
	which reproduces Eq.~\eqref{eq:dc}.
	
	When \(d=d_c\), the second eigenvalue is zero and the first one remains negative. Hence, the invariant \(D\)--\(V\) edge is tangent to the one-dimensional center eigenspace and serves as a local center manifold. Use
	\[
	u=z
	\]
	as the contract-first-cooperator frequency on this edge; the remaining coordinates satisfy
	\[
	x=0,
	\qquad
	y=1-u.
	\]
	
	Restriction to the \(D\)--\(V\) edge gives
	\[
	\begin{aligned}
		B(0,u)
		&=
		a-k+dH(u)
		+d(1-\beta)\Phi(1-u)
		+\beta d\Gamma(1-u,u).
	\end{aligned}
	\]
	The identity
	\[
	\Phi(1-u)
	=
	\Gamma(1-u,u)
	=
	\frac{(1-u)H(u)}{u},
	\]
	makes the \(\beta\)-dependence cancel. Consequently,
	\[
	\begin{aligned}
		B(0,u)
		&=
		a-k+dH(u)
		+d\frac{(1-u)H(u)}{u}\\
		&=
		a-k+d\frac{H(u)}{u}\\
		&=
		a-k+dh(u).
	\end{aligned}
	\]
	The resulting exact edge dynamics are
	\[
	\dot u
	=
	u(1-u)\left[a-k+dh(u)\right].
	\]
	
	Introduce the abbreviation
	\[
	T=c+k-\frac{rc}{N}.
	\]
	The relations
	\[
	a-k=-T
	\qquad\text{and}\qquad
	d_c=\frac{T}{n},
	\]
	imply
	\[
	a-k=-nd_c.
	\]
	At the critical value \(d=d_c\), the edge equation reduces to
	\[
	\dot u
	=
	d_cu(1-u)\left[h(u)-n\right].
	\]
	The binomial expansion, expressed through binomial coefficients, is
	\[
	(1-u)^n
	=
	1-\binom{n}{1}u
	+\binom{n}{2}u^2
	-\binom{n}{3}u^3
	+O(u^4)
	\]
	and therefore
	\[
	h(u)
	=
	n-\binom{n}{2}u
	+\binom{n}{3}u^2
	+O(u^3).
	\]
	Inserting this expansion into the edge equation produces
	\[
	\dot u
	=
	-\frac{d_cn(n-1)}{2}u^2
	+O(u^3),
	\]
	as reported in Eq.~\eqref{eq:center-manifold-D}.
	
	For the local unfolding, set
	\[
	\mu=d-d_c.
	\]
	Replacing \(d\) by \(d_c+\mu\) in the exact edge equation produces
	\[
	\dot u
	=
	n\mu u
	-
	\frac{d_cn(n-1)}{2}u^2
	+
	O(\mu u^2+u^3).
	\]
	For \(N\geq3\), the quadratic coefficient is strictly negative. In addition to the persistent full-defection branch \(u=0\), the reduced equation possesses the nontrivial branch
	\[
	u_*(\mu)
	=
	\frac{2\mu}{d_c(n-1)}
	+
	O(\mu^2).
	\]
	The tangential eigenvalue equals \(n\mu\) on \(u=0\), while on \(u=u_*(\mu)\) it is
	\[
	-n\mu+O(\mu^2).
	\]
	Hence, tangential stability is exchanged between the two branches at \(\mu=0\). When \(\mu>0\), the nontrivial branch lies in the admissible region \(u>0\) and is tangentially stable, whereas full defection is unstable in the \(V\) direction. The transition at \(d=d_c\) is therefore a transcritical boundary bifurcation.
	
	\subsection{Boundary equilibria and transverse invasion}
	
	\subsubsection{The \texorpdfstring{$C$--$D$ and $C$--$V$}{C--D and C--V} edges}
	\label{app:remaining-boundary-existence}
	
	Along the \(C\)--\(D\) edge, \(z=0\), so the contract is inactive. Because
	\[
	A(x,0)=a<0,
	\]
	the edge equation is
	\[
	\dot x=ax(1-x)<0
	\qquad (0<x<1).
	\]
	The strictly negative edge flow rules out any nontrivial \(C\)--\(D\) equilibrium.
	
	Along the \(C\)--\(V\) edge, \(y=0\), and consequently no deposit is forfeited. The payoff difference is
	\[
	P_C-P_V=k,
	\]
	the edge dynamics are
	\[
	\dot z=-kz(1-z).
	\]
	For \(k>0\), the edge contains no nontrivial equilibrium and its flow points from \(V\) to \(C\). At \(k=0\), every point on the edge is a nonhyperbolic equilibrium.
	
	\subsubsection{The nontrivial \texorpdfstring{$D$--$V$}{D--V} equilibrium}
	\label{app:dv-existence}
	
	Parameterize the invariant \(D\)--\(V\) boundary by the frequency
	\(z\) of contract-first cooperators. The unconditional-cooperator
	frequency vanishes on this boundary, while the defector frequency is
	fixed by population normalization. Substitution of the redistribution
	identities derived in~\ref{app:redistribution-identities}
	simplifies the payoff difference to
	\[
	B(0,z)
	=
	dh(z)-T.
	\]
	
	Accordingly, the edge dynamics take the form
	\[
	\dot z
	=
	z(1-z)\left[dh(z)-T\right].
	\]
	
	Any nontrivial boundary equilibrium
	\[
	E_{DV}:\qquad x=0,\quad y=1-z^*,\quad z=z^*
	\]
	in the range \(0<z^*<1\) must obey
	\[
	dh(z^*)=T.
	\]
	Solving this condition for \(d\) parameterizes the boundary branch by
	\[
	d(z^*)
	=
	\frac{T}{h(z^*)}.
	\]
	
	For \(N\geq3\),
	\[
	h'(z)
	=
	-\sum_{q=1}^{n-1}
	q(1-z)^{q-1}<0,
	\]
	with
	\[
	h(0)=n,
	\qquad
	h(1)=1.
	\]
	Accordingly, \(d(z^*)\) rises strictly from
	\[
	d(0)=\frac{T}{n}=d_c
	\]
	to
	\[
	d(1)=T.
	\]
	The two endpoints \(z^*=0\) and \(z^*=1\) represent \(D\) and \(V\), respectively.
	
	Since
	\[
	h(z^*)\in(1,n)
	\qquad
	\text{for }0<z^*<1,
	\]
	the equation \(dh(z^*)=T\) has a unique nontrivial solution precisely when
	\[
	1<\frac{T}{d}<n.
	\]
	Positivity of \(d\) transforms this condition into
	\[
	d<T<dn,
	\]
	which is Eq.~\eqref{eq:dv-existence}. Substitution of \(d_c=T/n\) gives the alternative form
	\[
	d_c<d<T.
	\]
	Hence, the \(D\)--\(V\) branch runs from \(D\) at \(d=d_c\) to \(V\) at \(d=T\).To classify the upper endpoint, set
	\[
	v=1-z,
	\qquad
	\nu=d-T.
	\]
	Since
	\[
	h(1-v)=1+v+O(v^2),
	\]
	the boundary dynamics near \((v,\nu)=(0,0)\) become
	\[
	\dot v
	=
	-\nu v-Tv^2
	+
	O(\nu v^2+v^3).
	\]
	Besides the persistent pure-\(V\) branch \(v=0\), the reduced equation
	has the nontrivial branch
	\[
	v_*(\nu)
	=
	-\frac{\nu}{T}
	+
	O(\nu^2),
	\]
	which lies in the admissible region for \(\nu<0\), or equivalently
	\(d<T\). The two branches exchange tangential stability at \(d=T\),
	establishing a boundary transcritical bifurcation.
	
	\subsubsection{Tangential and transverse stability}
	\label{app:dv-stability}
	
	At the equilibrium point \(E_{DV}\), the corresponding Jacobian is lower triangular. Its four entries are
	\[
	\begin{aligned}
		(J_{DV})_{11}&=A(0,z^*),\\
		(J_{DV})_{12}&=0,\\
		(J_{DV})_{21}&=z^*\!\left[(1-z^*)B_x(0,z^*)-A(0,z^*)\right],\\
		(J_{DV})_{22}&=z^*(1-z^*)B_z(0,z^*).
	\end{aligned}
	\]
	The derivative identity
	\[
	B_z(0,z^*)=dh'(z^*),
	\]
	then gives the tangential eigenvalue
	\[
	\lambda_z
	=
	z^*(1-z^*)dh'(z^*)<0.
	\]
	Thus, each nontrivial point of the \(D\)--\(V\) branch is stable in the tangential direction.
	
	The other diagonal entry is the transverse eigenvalue,
	\[
	\lambda_x=A(0,z^*).
	\]
At a boundary rest point, the equilibrium condition
\(dh(z^*)=T\) can be used to eliminate the quotient involving
\(H(z^*)\). The transverse eigenvalue consequently takes the
equivalent form
\[
\lambda_x
=
a+z^*T
+
(1-\beta)
\left[
(1-z^*)T
-dn(1-z^*)^n
\right].
\]
This is the boundary-equilibrium representation of
Eq.~\eqref{eq:lambda-x}. The boundary equilibrium \(E_{DV}\) is locally asymptotically stable in the full simplex for
	\[
	\lambda_x<0,
	\]
	and is transversely unstable for
	\[
	\lambda_x>0.
	\]
	
	The location \(z^*\) of the equilibrium does not depend on \(\beta\). Holding \(z^*\) fixed gives
	\[
	\frac{\partial\lambda_x}{\partial\beta}
	=
	-d\,\Omega(0,1-z^*,z^*).
	\]
	For \(0<z^*<1\),
	\[
	\Omega(0,1-z^*,z^*)>0,
	\]
	so
	\[
	\frac{\partial\lambda_x}{\partial\beta}<0.
	\]
	An increase in \(\beta\) consequently reduces the transverse invasion fitness of unconditional cooperators along the nontrivial boundary branch.
	
	\subsubsection{Normal form at the boundary--interior transition}
	\label{app:boundary-interior-bifurcation}
	
	Write
	\[
	(z_{\mathrm{tr}}^*,d_{\mathrm{tr}})
	\]
	for the point where the \(D\)--\(V\) boundary branch loses transverse stability. The two payoff differences vanish there:
	\[
	B(0,z_{\mathrm{tr}}^*;d_{\mathrm{tr}})=0
	\]
	and
	\[
	A(0,z_{\mathrm{tr}}^*;d_{\mathrm{tr}})=0.
	\]
	These two equalities mean that all three strategies have identical payoffs. In what follows, derivatives are evaluated at
	\[
	(x,z,d)
	=
	(0,z_{\mathrm{tr}}^*,d_{\mathrm{tr}})
	\]
	while \(k\) and \(\beta\) remain fixed.
	
	Since
	\[
	B_z(0,z_{\mathrm{tr}}^*;d_{\mathrm{tr}})
	=
	d_{\mathrm{tr}}h'(z_{\mathrm{tr}}^*)<0,
	\]
	the implicit-function theorem yields a locally unique smooth boundary branch \(z_b(d)\), characterized by
	\[
	B(0,z_b(d);d)\equiv0
	\]
	and
	\[
	z_b(d_{\mathrm{tr}})=z_{\mathrm{tr}}^*.
	\]
	Differentiation of this identity with respect to \(d\) yields
	\[
	B_z z_b'(d)+B_d=0.
	\]
	At the transition point, this relation gives
	\[
	z_b'(d_{\mathrm{tr}})
	=
	-\frac{B_d}{B_z}.
	\]
	
	Use the moving coordinate system
	\[
	u=x,
	\qquad
	w=z-z_b(d),
	\qquad
	\mu=d-d_{\mathrm{tr}}.
	\]
	In these coordinates, \(u\) is the displacement in the transverse ordinary-cooperator direction, whereas \(w\) is the tangential displacement from the continuing boundary branch.
	
	At \(\mu=0\), the eigenvalue in the tangential direction equals
	\[
	\lambda_z
	=
	z_{\mathrm{tr}}^*
	(1-z_{\mathrm{tr}}^*)
	B_z<0.
	\]
	The center eigenspace obtained from the linearized fast equation satisfies
	\[
	B_xu+B_zw=0.
	\]
	Accordingly, the local center manifold is represented by
	\[
	w
	=
	-\frac{B_x}{B_z}u
	+
	O(u^2,u\mu).
	\]
	
	The transverse equation is
	\[
	\dot x=xQ,
	\]
	with
	\[
	\begin{aligned}
		Q(u,w;\mu)
		&=
		(1-u)
		A\!\left(
		u,
		z_b(d_{\mathrm{tr}}+\mu)+w;
		d_{\mathrm{tr}}+\mu
		\right)\\
		&\quad-
		\left[
		z_b(d_{\mathrm{tr}}+\mu)+w
		\right]
		B\!\left(
		u,
		z_b(d_{\mathrm{tr}}+\mu)+w;
		d_{\mathrm{tr}}+\mu
		\right).
	\end{aligned}
	\]
	At criticality, \(Q=0\). Along the boundary branch, differentiation of \(Q\) with respect to the unfolding parameter gives
	\[
	\alpha
	=
	A_d+A_z z_b'(d_{\mathrm{tr}})
	=
	A_d-\frac{A_zB_d}{B_z}.
	\]
	Differentiating instead in the center direction produces
	\[
	\begin{aligned}
		b
		&=
		\left(A_x-z_{\mathrm{tr}}^*B_x\right)
		-
		\left(A_z-z_{\mathrm{tr}}^*B_z\right)
		\frac{B_x}{B_z}\\
		&=
		A_x-\frac{A_zB_x}{B_z}.
	\end{aligned}
	\]
	The resulting reduced normal form is
	\begin{equation}
		\dot u
		=
		u\left[
		\alpha\mu+bu
		+
		O(\mu^2,\mu u,u^2)
		\right],
	\end{equation}
	where
	\[
	\alpha
	=
	A_d-\frac{A_zB_d}{B_z},
	\qquad
	b
	=
	A_x-\frac{A_zB_x}{B_z}.
	\]
	
	Under the baseline parameter values
	\[
	N=5,\qquad
	r=3,\qquad
	c=1,\qquad
	k=0.25,\qquad
	\beta=0.45,
	\]
	the transition occurs at
	\[
	z_{\mathrm{tr}}^*\approx0.4148,
	\qquad
	d_{\mathrm{tr}}\approx0.3054.
	\]
	Evaluation at this point yields
	\[
	\alpha\approx1.5531>0,
	\qquad
	b\approx-0.4455<0,
	\qquad
	\lambda_z\approx-0.2371<0.
	\]
	In addition to the boundary branch \(u=0\), the normal form contains the nontrivial steady-state branch
	\[
	u_*(\mu)
	=
	-\frac{\alpha}{b}\mu
	+
	O(\mu^2)
	\approx
	3.4862\mu+O(\mu^2).
	\]
	Since
	\[
	-\frac{\alpha}{b}>0,
	\]
	the interior branch lies inside the physical simplex when \(\mu>0\). On the boundary branch, the center eigenvalue is
	\[
	\alpha\mu,
	\]
	while on the interior branch it is
	\[
	-\alpha\mu+O(\mu^2).
	\]
	The two branches exchange transverse stability at \(\mu=0\), with the tangential eigenvalue remaining negative. Hence, the boundary--interior transition is transcritical.
	
	\subsection{Interior coexistence}

	\subsubsection{Existence}
	\label{app:interior-existence}
	
	Let \(E_*\) be a state in the interior of the strategy simplex.
	Because every strategy has a positive frequency at such a state,
	stationarity of the replicator dynamics requires each strategy to
	earn the population-average payoff. In terms of the two payoff
	differences, this requirement is
	\[
	\left.A\right|_{E_*}
	=
	\left.B\right|_{E_*}
	=
	0.
	\]
	Conversely, these two equalities make both components of the reduced
	replicator system vanish. They are therefore necessary and sufficient
	for interior coexistence. Equivalently, the three strategy payoffs
	satisfy
	\[
	P_C=P_D=P_V.
	\]
	
	\subsubsection{Local stability}
	\label{app:interior-stability}
	
	Evaluation of the general Jacobian at \(E_*\) gives
	\[
	\begin{aligned}
		(J_*)_{11}&=x^*[(1-x^*)A_x-z^*B_x],\\
		(J_*)_{12}&=x^*[(1-x^*)A_z-z^*B_z],\\
		(J_*)_{21}&=z^*[(1-z^*)B_x-x^*A_x],\\
		(J_*)_{22}&=z^*[(1-z^*)B_z-x^*A_z],
	\end{aligned}
	\qquad\text{at }(x^*,z^*).
	\]
	The determinant simplifies to
	\[
	\det(J_*)
	=
	x^*z^*y^*
	\left(A_xB_z-A_zB_x\right),
	\]
	while the trace is
	\[
	\begin{aligned}
		\operatorname{tr}(J_*)
		&=
		x^*[(1-x^*)A_x-z^*B_x]\\
		&\quad+
		z^*[(1-z^*)B_z-x^*A_z].
	\end{aligned}
	\]
	The eigenvalues are consequently
	\[
	\lambda_{\pm}
	=
	\frac{
		\operatorname{tr}(J_*)
		\pm
		\sqrt{
			\operatorname{tr}(J_*)^2-4\det(J_*)
		}
	}{2}.
	\]
	Accordingly, \(E_*\) is locally asymptotically stable under the conditions
	\[
	\operatorname{tr}(J_*)<0,
	\qquad
	\det(J_*)>0,
	\]
	which are the criteria stated in Eq.~\eqref{eq:internal-stability}.
	
	Within the stable region, introduce the discriminant
	\[
	\Delta_*
	=
	\operatorname{tr}(J_*)^2
	-
	4\det(J_*).
	\]
	If
	\[
	\Delta_*>0,
	\]
	the two eigenvalues are negative and real, making \(E_*\) a stable node. For
	\[
	\Delta_*<0,
	\]
	they form a complex-conjugate pair with negative real parts, so \(E_*\) is a stable focus. Equality,
	\[
	\Delta_*=0
	\]
	identifies the node--focus transition.
	
	If
	\[
	\det(J_*)<0,
	\]
	then \(E_*\) is a saddle. When
	\[
	\det(J_*)>0
	\qquad\text{and}\qquad
	\operatorname{tr}(J_*)>0,
	\]
	the equilibrium is unstable. Linearization does not determine stability if
	\[
	\det(J_*)=0,
	\]
	or if
	\[
	\det(J_*)>0
	\qquad\text{and}\qquad
	\operatorname{tr}(J_*)=0.
	\]
	\section*{Acknowledgements}
	This research was supported by the Yunnan Fundamental Research Projects (No.~202501AT070453), the Central Guidance Fund for Local Science and Technology Development (No.~202407AB110006), the Yunnan Science and Technology Talent Program (No.~202305AC160049), the Research Fund of Yunnan University of Finance and Economics (No.~2025D05), and the National Research, Development and Innovation Office (NKFIH) under Grant No.~K142948.
	
	\section*{CRediT authorship contribution statement}
	
	Shulan Li: Conceptualization, Methodology, Formal analysis, Writing -- original draft. Yuting Dong: Software, Validation, Visualization, Writing -- review and editing. Wenli Ding: Supervision, Project administration, Funding acquisition, Writing -- review and editing. Jun He: Investigation, Formal analysis, Validation. Attila Szolnoki: Funding acquisition, Writing -- review and editing.
	
	\section*{Declaration of competing interest}
	
	The authors declare that they have no known competing financial interests or personal relationships that could have appeared to influence the work reported in this paper.
	
	\section*{Data and code availability}
	
	No empirical datasets were used in this study. All reported results were obtained from analytical derivations and numerical solutions of the model. The custom code used to generate the numerical results and figures is available from the corresponding author upon reasonable request.
	
	\section*{Declaration of generative AI and AI-assisted technologies in the writing process}
	
	During the preparation of this work, the authors used ChatGPT (OpenAI) and Kimi (Moonshot AI) in order to improve the readability and language of the manuscript and to assist with LaTeX formatting. After using these tools, the authors reviewed and edited the content as needed and take full responsibility for the content of the publication.
	
	\clearpage
	
%

\end{document}